%% file: main_pqc_iec104_ieee.tex
\documentclass[journal]{IEEEtran}

\usepackage[utf8]{inputenc}
\usepackage[T1]{fontenc}
\usepackage{cite}
\usepackage{amsmath,amssymb}
\usepackage{array}
\usepackage{booktabs}
\usepackage{graphicx}
\usepackage[hidelinks]{hyperref}
\usepackage{xurl}
\usepackage{enumitem}
\usepackage{pifont}
\usepackage{xcolor}
\usepackage[acronym]{glossaries}

\glsdisablehyper
\input{acronyms}

\begin{document}

\title{Post-Quantum TLS~1.3 for IEC~60870-5-104 Telecontrol: Wire-Level Overhead, TCP Congestion Window Stalls, and Mitigation Analysis}

\author{Ferran~Bohigas-Daranas,~\IEEEmembership{Member,~IEEE},
        Hamid~Latif-Mart\'inez,
        Oriol~Gomis-Bellmunt,~\IEEEmembership{Fellow,~IEEE},
        Eduardo~Prieto-Araujo,~\IEEEmembership{Senior~Member,~IEEE},
        and~Pere~Barlet-Ros%
\thanks{Manuscript submitted to \textit{IEEE Transactions on Smart Grid} for peer review. This work was supported by the HP2C-DT project (EU NextGenerationEU/PRTR TED2021-130351B-C21), BLOSSOMS (PID2024-158530OB-I00, MICIU/AEI/10.13039/501100011033 and ERDF/EU), GRAPHS4SEC (PCI2023-145974-2), and ICREA.}%
\thanks{F.~Bohigas-Daranas, O.~Gomis-Bellmunt, and E.~Prieto-Araujo are with CITCEA, Universitat Polit\`ecnica de Catalunya (UPC), Barcelona, Spain (e-mail: ferran.bohigas@upc.edu).}%
\thanks{H.~Latif-Mart\'inez and P.~Barlet-Ros are with BNN, Universitat Polit\`ecnica de Catalunya (UPC), Barcelona, Spain; P.~Barlet-Ros is also with Hypergraph, Barcelona, Spain.}}

\markboth{IEEE TRANSACTIONS ON SMART GRID}%
{Bohigas-Daranas \MakeLowercase{\textit{et al.}}: Post-Quantum TLS~1.3 for IEC~60870-5-104 Telecontrol}

\maketitle
\glsresetall

\begin{abstract}

Power-grid telecontrol links using IEC~60870-5-104 (IEC~104) can stay in service for 15--25 years, leaving recorded traffic exposed to ``harvest now, decrypt later'' attacks and future credentials vulnerable to quantum forgery. Unlike standard websites that usually authenticate only the server, IEC~62351-3 requires mutual TLS (mTLS), where both the control center and the substation device verify each other. Today's deployments already span multiple legacy cryptographic options. This paper compares post-quantum cryptography (PQC) candidates (FIPS~203 ML-KEM and FIPS~204 ML-DSA), hybrid combinations, and classical baselines integrated into an active IEC~104 stack (OpenSSL~3.5.10 in \texttt{tinyRTU}) across 15 mTLS profiles. We evaluated how connection setup and session startup behave under realistic network and hardware conditions, varying link speeds (19.2~kbit/s to 1~Mbit/s), 2\% packet loss, tunnel packet-size limits, TCP initial congestion windows (IW), certificate-chain depths, socket write coalescing (\texttt{TCP\_CORK}), and reconnect/resumption strategies (PSK), using experiments on a laptop (Linux/WSL2) and between the laptop and a Raspberry~Pi~3~A+ representing constrained substation hardware. Results show that hybrid ML-KEM with ECDSA prevents immediate decryption risks without adding extra wide-area stalls on 100~ms links, whereas larger ML-DSA certificate chains can exceed TCP's 10-packet startup allowance and add 100--200~ms delays. Coalescing writes with \texttt{TCP\_CORK}, pruning certificate chains, and using PSK resumption reduce these stalls under favorable limits, while sub-64~kbit/s links become serialization-bound (up to $\sim$6.1~s at 64~kbit/s and 19.51~s in a preliminary 19.2~kbit/s check) and Raspberry~Pi~3~A+ handshakes complete in 18.6--22.6~ms.
\end{abstract}

\begin{IEEEkeywords}
IEC~60870-5-104, IEC~62351-3, Post-Quantum Cryptography, Mutual TLS, ML-KEM, ML-DSA, TCP IW10, Smart Grid.
\end{IEEEkeywords}

\section{Introduction}\label{sec:intro}
Wide-area supervisory telecontrol in electric transmission and distribution grids relies on \gls{iec}~60870-5-104 (aka IEC 104) over \gls{tcpip}. Originally specified without native encryption or authentication, plaintext IEC~104 sessions are exposed to eavesdropping and unauthorized switching, as demonstrated in the 2016 Industroyer and 2022 Industroyer2 substation campaigns~\cite{cherepanov2017win32,eset_industroyer2_2022}. \gls{iec}~62351-3 (Edition~2.0, 2023~\cite{iec62351_3_2023}) therefore mandates mutually authenticated \gls{tls}~1.2 or TLS~1.3 tunnels over TCP port~19998 using X.509 certificates. Because utility \glspl{rtu} remains deployed for 15--25~years, long-term cryptographic planning must track NIST~IR~8547 (Final, Oct.~2026), which expands the Nov.~2024 draft to deprecate all quantum-vulnerable public-key algorithms after 2030 regardless of key strength and disallow them after 2035, while permitting hybrid key establishment during transition~\cite{nist_ir_8547}. Because NIST~IR~8547 is US federal policy, its direct regulatory applicability to non-US federal utilities depends on sector mandates alongside the European NIS Cooperation Group roadmap~\cite{eu_nis_pqc_roadmap_2025,eu_pqc_roadmap_2024}, anchored by FIPS~203 (\texttt{ML-KEM})~\cite{nist_fips_203}, FIPS~204 (\texttt{ML-DSA})~\cite{nist_fips_204}, and FIPS~205 (\texttt{SLH-DSA})~\cite{nist_fips_205}.

Transitioning IEC~104 to post-quantum cryptography creates a transport-layer system challenge alongside cryptographic computation. For protection and telecontrol engineers, the two asymmetric components carry fundamentally different risk timelines: confidentiality risk is immediate for recorded traffic under quantum-vulnerable key establishment (HNDL), whereas the principal quantum risk to digital signatures is future forgery of CA or endpoint credentials over 15--25~year RTU certificate lifetimes once a cryptanalytically relevant quantum computer (CRQC) arrives, enabling subsequent impersonation and making \texttt{ML-DSA} migration lead time critical. Crucially, \texttt{ML-DSA} public keys, certificates, and signatures expand handshake TCP payload $3.1$--$8.7\times$ beyond hybrid \texttt{ML-KEM}. Under bilateral \gls{mtls}, these kilobyte-scale flights collide with TCP's startup sending allowance (10 packets under Linux \texttt{IW10}), certificate-chain depth (sending only the endpoint's own end-entity, often termed ``leaf,'' certificate at the tip of the CA tree vs.\ adding an intermediate CA, \texttt{ICA}), packetization, and narrowband feeder bitrates, forcing idle RTT stalls. Critically, standard TLS tools only time \texttt{Setup} (stopping after server authentication in Flight~2) and miss stalls during the client's subsequent authentication flight (Flight~3), so we jointly measure \texttt{To-STARTDT} through IEC~104 session activation (\texttt{STARTDT\_CON}).

Existing smart-grid literature leaves this interaction unquantified (Table~\ref{tab:related-work}). Prior studies span surveys~\cite{hussain2020review,gunduz2020cyber,wright2016limitations}, IEC~62351 quantum risk audits~\cite{goncalves2025quantum}, 87L \gls{aead}~\cite{castillo2026routable}, SM2--Falcon schemes~\cite{lan2026hybrid}, WAMS testbeds~\cite{adhikari2017wams}, server-auth web PQC-TLS and download-latency studies~\cite{paquin2020pq,sikeridis2020pq,sosnowski2023pqtls,kampanakis2024ttlb}, and PKI/mTLS designs covering mixed chains~\cite{paul2022mixed}, intermediate-CA suppression~\cite{kampanakis_scas_ica}, KEMTLS~\cite{schwabe2020kemtls}, Merkle Tree Certificates~\cite{ietf_plants_mtc}, and a generic mTLS preprint~\cite{rahul2026mtls}. None evaluated these transport dynamics inside an active IEC~60870-5-104 / IEC~62351-3 stack under IEC~104 session-start (\texttt{STARTDT}) timing, client Flight~3 congestion, and OpenSSL flushing large handshakes across separate partial writes (\textit{write chunking}).

\begin{table*}[t]
\centering
\caption{Comparison of Related Smart Grid and Post-Quantum TLS Studies Relative to This Work\label{tab:related-work}}
\setlength{\tabcolsep}{1.8pt}
\renewcommand{\arraystretch}{1.07}
\scriptsize
\begin{tabular*}{\textwidth}{@{\extracolsep\fill}>{\raggedright\arraybackslash}p{0.18\textwidth}>{\raggedright\arraybackslash}p{0.15\textwidth}>{\raggedright\arraybackslash}p{0.21\textwidth}>{\raggedright\arraybackslash}p{0.19\textwidth}>{\raggedright\arraybackslash}p{0.22\textwidth}@{}}
\toprule
Literature Group & Target Domain & Crypto / PKI Scope & Testbed / Evaluation & Gap Addressed Here \\
\midrule
Grid security surveys~\cite{hussain2020review,gunduz2020cyber,wright2016limitations,goncalves2025quantum} & IEC~62351 / smart grids & Classical or conceptual PQC risk & Qualitative synthesis only & No live protocol bytes, handshakes, or WAN runs \\
Protection \& WAMS~\cite{castillo2026routable,lan2026hybrid,adhikari2017wams} & 87L L2 / WAMS / auth & Symmetric AEAD; classical/SM2--Falcon & GOOSE / WAMS / simulation & Non-FIPS sigs or non-TLS; no OpenSSL~3.5 IEC~104 \\
Web PQC-TLS~\cite{paquin2020pq,sikeridis2020pq,sosnowski2023pqtls,kampanakis2024ttlb} & Server-auth web / bulk TLS & Draft \& NIST PQC (\texttt{ML-KEM}/\texttt{ML-DSA}) & \texttt{IW10} \& web download latency & Unilateral auth; omits IEC~62351-3 Flight~3 \& \texttt{CORK} \\
PKI hierarchy \& mTLS~\cite{paul2022mixed,kampanakis_scas_ica,schwabe2020kemtls,ietf_plants_mtc,rahul2026mtls} & TLS~1.3 hierarchies / generic mTLS & Mixed chains, intermediate-CA suppr., KEMTLS, Merkle Tree Certs, mTLS & Architectural or generic mTLS profiling & Omits IEC~104 \texttt{STARTDT}, OpenSSL write chunking, \& ARM RTU \\
This work & IEC~60870-5-104 / 62351-3 & FIPS~203/204, hybrids, forward-secret TLS~1.2 & Active stack, namespace WAN, $N{=}500$ loss, RPi~3A+ & To our knowledge, first 62351-3 PQC stack, Flight~3 stall, \texttt{leaf + ICA}, chunking/\texttt{CORK}. \\
\bottomrule
\end{tabular*}
\end{table*}

We address three research questions: (RQ1)~how TLS~1.3 configurations integrating NIST-standardized post-quantum and hybrid primitives alter handshake wire size (total number of bytes actually transmitted on the Ethernet link during the handshake) and connection latency in IEC~104; (RQ2)~under which certificate-chain depths (single-tier endpoint-only \texttt{no\_root} vs.\ two-tier \texttt{leaf + ICA}), packetization patterns, and TCP initial windows PQC handshakes incur congestion stalls; and (RQ3)~to what extent chain pruning, socket write coalescing, and Pre-Shared Key (PSK) resumption mitigate these stalls on constrained links and Linux ARM hardware. Our core contributions are as follows:
\begin{enumerate}[label=\arabic*),leftmargin=*,nosep]
    \item Protocol- and packet-level characterization inside IEC~62351-3 (RQ1): We integrate FIPS~203/204 (\texttt{ML-KEM}, \texttt{ML-DSA}, and \texttt{SecP256r1MLKEM768}) via OpenSSL~3.5.10 into an active IEC~104 stack (\texttt{tinyRTU}~\cite{tinyrtu_repo}) and quantified wire framing and setup delay across 15 bilateral mTLS baselines, single- vs.\ two-tier PKIs, multi-RTT WANs, 19.2~kbit/s--1~Mbit/s links, $N=500$ loss trials, and a Raspberry Pi~3~A+ ARM prototype.
    \item Isolation of client-direction Flight~3 mTLS stalls (RQ2): Confirming server-side \texttt{IW10} and chain-depth thresholds in telecontrol, mixed server/client ablations isolate how mutual \texttt{ML-DSA} authentication injects $+1$-RTT stalls into client Flight~3 (\texttt{To-STARTDT} vs.\ \texttt{Setup}), backed by a 32-condition (8 profiles $\times$ 4 \texttt{IW} sizes) slow-start consistency check.
    \item Diagnosis of OpenSSL write chunking, tunnel MTU cliffs, and \texttt{TCP\_CORK} (RQ3): We show how uncoalesced OpenSSL writes overflow \texttt{IW10} below 14,480~B and evaluate Linux \texttt{TCP\_CORK} coalescing down to IPsec/Generic Routing Encapsulation (GRE)-representative tunnel limits (emulated via interface MTU without tunnel encryption). We also evaluate TLS~1.3 PSK resumption alongside its operational policy bounds.
\end{enumerate}

\section{Background and Analytical Model}\label{sec:background}

\subsection{IEC~60870-5-104, IEC~62351-3, and TLS~1.2 vs.\ TLS~1.3}\label{sec:104-62351}
IEC~60870-5-104 carries balanced substation telemetry over persistent \gls{tcpip} connections (port~2404). Each \gls{apdu} comprises a 6-octet APCI header (start byte \texttt{0x68}, length $L \le 253$, four control octets) framing I-format application data (periodic analog measurements \texttt{M\_ME\_NC\_1} and \texttt{M\_ME\_TF\_1}, binary events \texttt{M\_SP\_TB\_1}, General Interrogation requests \texttt{C\_IC\_NA\_1}, and 16-byte single-point switching commands \texttt{C\_SC\_NA\_1}, among other Application Service Data Unit (ASDU) types), S-format acknowledgments, or U-format link controls (like \texttt{STARTDT act}/\allowbreak\texttt{con}). Link supervision relies on six configurable parameters: window limits $k=12$ (maximum unacknowledged I-format APDUs a sender may transmit before pausing) and $w=8$ (maximum I-format APDUs a receiver accumulates before sending an S-format acknowledgment), plus timers \texttt{t0} (30~s TCP connection-establishment timeout), \texttt{t1} (15~s APDU acknowledgment timeout), \texttt{t2} (10~s delayed ACK), and \texttt{t3} (20~s keep-alive period). TLS negotiation runs after TCP setup and therefore does not automatically expire IEC~104's \texttt{t0} or \texttt{t1} timers. Instead, the operational delay impact depends on each endpoint's TLS/security handshake watchdog (default 10~s in \texttt{tinyRTU}) and reconnect policy since \texttt{t1} supervises APDUs only after \texttt{STARTDT} activation. IEC~62351-3:2023~\cite{iec62351_3_2023} enforces bilateral X.509 \gls{mtls} over port~19998 (T-Profile), doubling handshake credentials relative to server-only TLS.

Because IEC~62351-3 permits TLS~1.2 and TLS~1.3, our TLS~1.2 references use forward-secret Elliptic Curve Diffie--Hellman Ephemeral (\texttt{ECDHE}, \texttt{P-256}) suites (\texttt{TLS\_ECDHE\_\allowbreak RSA\_WITH\_\allowbreak AES\_128\_\allowbreak GCM\_SHA256}, \texttt{0xc02f}; \texttt{TLS\_ECDHE\_\allowbreak ECDSA\_WITH\_\allowbreak AES\_128\_\allowbreak GCM\_SHA256}, \texttt{0xc02b}) rather than legacy static RSA key transport. Even with \texttt{ECDHE}, TLS~1.2 requires 2~RTTs after TCP \texttt{ACK} and sends certificates in cleartext ($\sim$305~ms vs.\ $\sim$204~ms WAN setup). TLS~1.3~\cite{rfc8446} removes static RSA transport and renegotiation, sends speculative \texttt{key\_share} extensions in Flight~1 (1-RTT full handshake), supports ephemeral \texttt{ECDHE} or hybrid PQC key exchange (and PSK modes \texttt{psk\_ke} vs.\ \texttt{psk\_dhe\_ke}), encrypts server/client \{\texttt{Certificate}, \texttt{CertificateVerify}, \texttt{Finished}\} in Flights~2--3, and protects Phase~2 IEC~104 APDUs in our configuration with the symmetric cipher \texttt{AES-256-GCM} ($+22$~B TLS~1.3 record framing).

\begin{figure*}[t]
    \centering
    \includegraphics[width=0.82\textwidth]{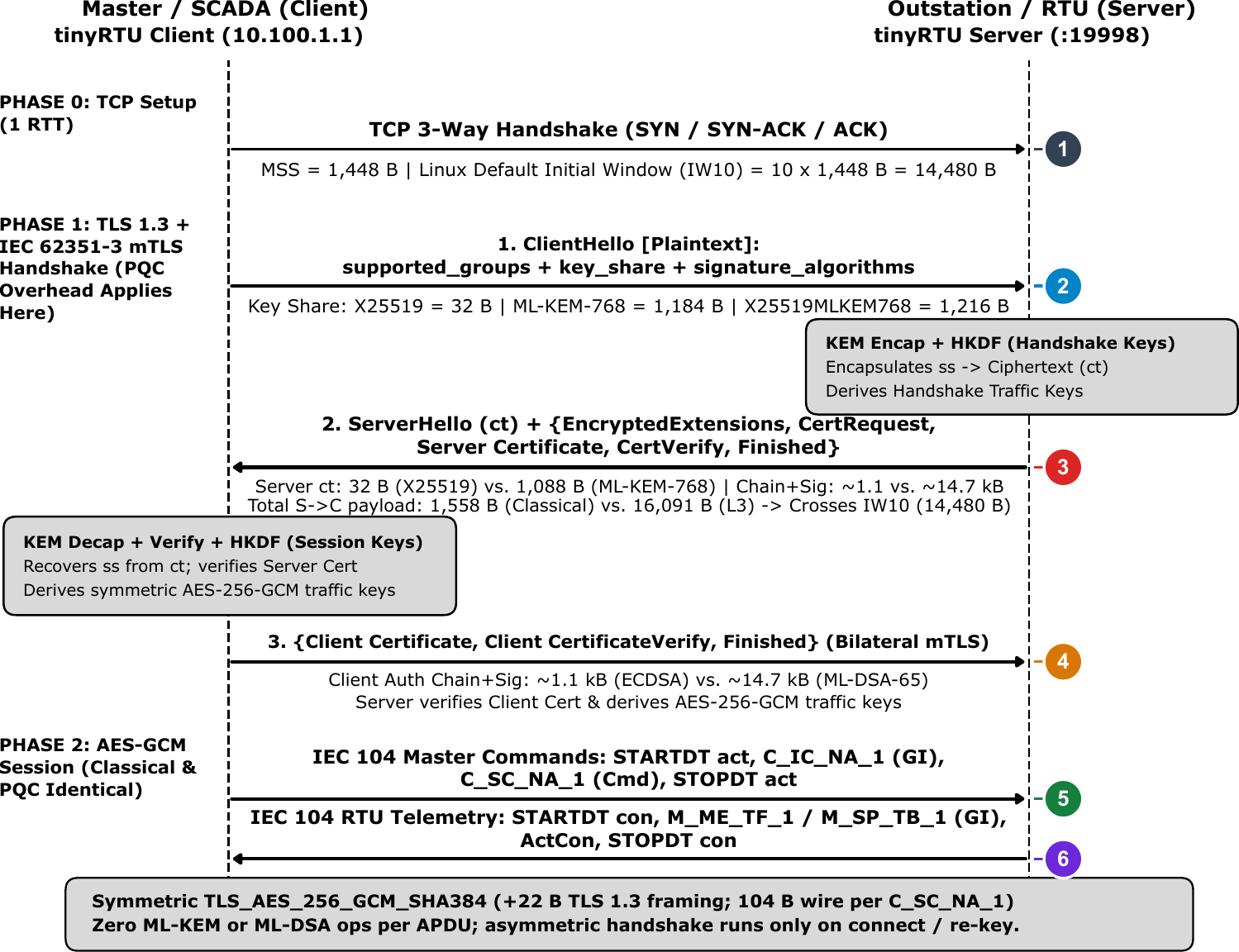}
    \caption{Protocol sequence diagram of TLS~1.3 with IEC~62351-3 bilateral mTLS over IEC~60870-5-104. Numbered badges match Fig.~\ref{fig:pqc-wireshark}: \ding{182}~TCP 3-way setup; \ding{183}~Flight~1 \texttt{ClientHello} + key share; \ding{184}~Flight~2 server auth; \ding{185}~Flight~3 client auth; \ding{186}~master \texttt{STARTDT act}/commands; and \ding{187}~RTU \texttt{STARTDT con} and steady-state encrypted telemetry.}
    \label{fig:tls-mechanics}
\end{figure*}

Separating asymmetric setup from symmetric steady-state transport explains why PQC affects connection establishment rather than periodic telecontrol (numbered steps \ding{182}--\ding{187} in Figs.~\ref{fig:tls-mechanics}--\ref{fig:pqc-wireshark}):
\begin{itemize}[leftmargin=*,nosep]
    \item Phase~0 (\ding{182} TCP setup, 1~RTT): Three-way handshake (\texttt{SYN}/\texttt{SYN-ACK}/\texttt{ACK}) governed by Linux \texttt{IW10} ($\le 10$ segments / 14,480~B at 1,448-B \gls{mss}, the maximum TCP payload per IP packet).
    \item Phase~1 (TLS~1.3 mTLS handshake): Flight~1 (\ding{183}) carries \texttt{ClientHello} + \texttt{key\_share}; Flight~2 (\ding{184}) returns \texttt{ServerHello} + encrypted server credentials; Flight~3 (\ding{185}) transmits encrypted client \{\texttt{Certificate}, \texttt{CertificateVerify}, \texttt{Finished}\}.
    \item Phase~2 (\ding{186}--\ding{187} Steady-state data): Master commands (\ding{186}) and RTU confirmation/telemetry (\ding{187}) run solely under symmetric \texttt{AES-256-GCM} ($+22$-B framing).
\end{itemize}
Here \texttt{Setup} captures Phases~0--1 through client \texttt{SSL\_connect()} return (\ding{184}), whereas \texttt{To-STARTDT} extends through client Flight~3 (\ding{185}) and \texttt{STARTDT\_CON} (\ding{187}).

\subsection{PQC Algorithms, Classical Substitutions, and TCP Slow-Start Behavior}\label{sec:analytic-model}
\paragraph*{Cryptographic roles and payload sizes} Every TLS~1.3 connection splits cryptography into three uses:
\begin{itemize}
\item (i)~key exchange (\texttt{ECDHE}, \texttt{ML-KEM}, or a hybrid of both) establishes a fresh ephemeral shared secret in Flights~1--2;
\item (ii)~endpoint certificates and handshake signatures (\texttt{X.509} CA chains plus live \texttt{CertificateVerify} signatures using \texttt{RSA}, \texttt{ECDSA}, or \texttt{ML-DSA}) bind peer identity in Flights~2--3;
\item (iii)~symmetric data encryption (\texttt{AES-256-GCM} with \texttt{SHA-384}) protects Phase~2 IEC~104 APDUs unchanged, retaining a $\sim$128-bit margin against idealized Grover search~\cite{nist_ir_8547}.
\end{itemize}
Table~\ref{tab:pqc-primitives} lists the NIST parameter sets integrated into TLS~1.3 across NIST Categories~Cat~1/2 (\texttt{ML-KEM-512} + \texttt{ML-DSA-44}), Cat~3 (\texttt{ML-KEM-768} + \texttt{ML-DSA-65}), and Cat~5 (\texttt{ML-KEM-1024} + \texttt{ML-DSA-87}). Whereas \texttt{ML-KEM} key-exchange payloads add only 800--1,568~B, \texttt{ML-DSA} inflates DER end-entity certificates to 4,196--7,683~B (plus 4,085--7,576~B per CA cert); combining one end-entity cert ($\sim$5.7~kB), one CA cert ($\sim$5.6~kB), one signature ($\sim$3.3~kB), and KEM framing puts a two-cert Cat~3 flight at 15.8--16.1~kB/direction, exceeding Linux's 14,480-B 10-packet budget. In practice, TLS~1.3 deployments choose between three certificate-chain options: (a)~an unpruned flat chain redundantly transmitting both the endpoint certificate and the already-trusted root (\texttt{with\_root}, e.g., up to 21.8~kB at Cat~5), (b)~the standard TLS~1.3 practice (RFC~8446 \S4.4.2) of a single-tier endpoint-only (\texttt{no\_root}) chain sending only the peer's end-entity certificate because the root CA is pre-installed locally, or (c)~a two-tier \texttt{leaf + ICA} hierarchy transmitting the end-entity certificate plus an Intermediate CA (\texttt{ICA}), which adds another 4.1--7.6~kB CA certificate.

\paragraph*{Hybrid vs.\ Pure PQC Migration} A \textit{hybrid} profile (\texttt{X25519MLKEM768} or \texttt{SecP256r1MLKEM768} with \texttt{ECDSA} certs) pairs classical \texttt{ECDHE} and \texttt{ML-KEM} into one shared secret, stopping HNDL immediately with modest wire overhead ($\sim$1.2~kB/dir) and remaining secure if either primitive holds, though certificates stay quantum-vulnerable. A \textit{pure PQC} profile (\texttt{ML-KEM} + \texttt{ML-DSA}) replaces both key exchange and signatures with FIPS~203/204 lattice primitives for full quantum resistance at the cost of multi-kilobyte certificate flights.

\begin{table*}[t]
\centering
\caption{NIST PQC Algorithms Integrated into tinyRTU: Role, Classical Counterparts Replaced, Cat., and Sizes\label{tab:pqc-primitives}}
\setlength{\tabcolsep}{1.5pt}
\renewcommand{\arraystretch}{1.06}
\fontsize{6.1}{7.1}\selectfont
\begin{tabular*}{\textwidth}{@{\extracolsep\fill}lllrrrr@{}}
\toprule
(Standard) & NIST Cat. (Strength) & Exact TLS~1.3 Role \& Classical Replaced & Public Key & Ciphertext / Sig. & DER End-Entity Cert \\
\midrule
\texttt{ML-KEM-512} (FIPS~203) & Cat~1 (AES-128) & Key exchange; replaces \texttt{X25519}/\texttt{ECDHE P-256} & 800\,B & 768\,B ct & \textit{N/A (KEX only)} \\
\texttt{ML-KEM-768} / Hybrids (FIPS~203) & Cat~3 (AES-192) & Key exchange; replaces or augments \texttt{X25519}/\texttt{P-256} & 1,184\,B & 1,088\,B ct & \textit{N/A (KEX only)} \\
\texttt{ML-KEM-1024} (FIPS~203) & Cat~5 (AES-256) & High-margin key exchange; replaces \texttt{ECDHE P-384/521} & 1,568\,B & 1,568\,B ct & \textit{N/A (KEX only)} \\
\texttt{ML-DSA-44} (FIPS~204) & Cat~2 (SHA-256) & Endpoint certs \& \texttt{CertVerify}; replaces \texttt{RSA}/\texttt{ECDSA P-256} & 1,312\,B & 2,420\,B sig & 4,196\,B \\
\texttt{ML-DSA-65} (FIPS~204) & Cat~3 (AES-192) & Endpoint certs \& \texttt{CertVerify}; replaces \texttt{ECDSA P-384} & 1,952\,B & 3,309\,B sig & 5,725\,B \\
\texttt{ML-DSA-87} (FIPS~204) & Cat~5 (AES-256) & Endpoint certs \& \texttt{CertVerify}; replaces \texttt{ECDSA P-521} & 2,592\,B & 4,627\,B sig & 7,683\,B \\
\texttt{ECDSA P-256} (Baseline Ref.) & Classical & Classical endpoint certs \& authentication reference & 65\,B & $\sim$71\,B sig & 606\,B \\
\midrule
\multicolumn{6}{@{}p{\textwidth}@{}}{\textit{Notes:} NIST Cat. calibrates equivalent brute-force or collision resistance against classical AES-128/192/256 or SHA-256. Hybrids append $+32$ or $+65$\,B \texttt{ECDHE} shares to \texttt{ML-KEM-768}. Public Key / Ciphertext / Sig.: raw key, KEM \texttt{ct}, or \texttt{ML-DSA}/ECDSA \texttt{sig} (\textit{N/A}: KEMs do not sign certs). DER End-Entity Cert: measured endpoint cert bytes in \texttt{tinyRTU}.} \\
\bottomrule
\end{tabular*}
\end{table*}

\paragraph*{How Linux Packet Accounting and TCP Slow Start Create Stalls} Although RFC~5681 congestion control is byte-based, Linux's TCP output engine (\texttt{net/ipv4/tcp\_output.c} in Linux~6.6 and~6.18) counts whole queued packets (\texttt{tp->snd\_cwnd}), so even a partial-MSS segment ($<1{,}448$~B TCP payload) consumes one full window slot. Because \texttt{TCP\_NODELAY} flushes each write immediately, OpenSSL~3.5.10 performs uncoalesced writes via \texttt{SSL\_set\_fd()}. Thus in Cat~5 endpoint-only (\texttt{no\_root}) traces ($4{,}096+5{,}401+4{,}731=14{,}228\text{ B} < 14{,}480\text{ B}$, consistent with record-level writes without direct \texttt{strace} logs), tail fragments emit 11--12 segments ($>10$, forcing a stall), whereas coalescing via Linux \texttt{TCP\_CORK} packs the same bytes into 10 segments (0~stalls).

Under standard slow start beginning at initial window \texttt{IW} ($W_0$ packets), the window doubles every acknowledged RTT: Round~1 transmits $W_0$ packets, Round~2 $+2W_0$ ($3W_0$ cumulative), Round~3 $+4W_0$ ($7W_0$ cumulative), and so on. For example, sending 12 segments with a 10-segment window (\texttt{IW10}) delivers 10 in Round~1 and stalls one extra RTT for the remaining 2 segments in Round~2. Delivering an observed flight takes $R$ total RTT turns ($1$ transmission turn plus $R-1$ stall rounds), so TCP setup ($1$~RTT), server auth ($R_2$ turns), and client auth plus \texttt{STARTDT} ($R_3$ turns, adding $1$ command packet and doubling an \texttt{IW = 2} client window to $4$ when a 2-segment \texttt{ClientHello} fills \texttt{IW}) yield $(1 + R_2 + R_3)$ RTTs plus serialization and CPU time (at 64~kbit/s, overlapping turns run $\sim$5--7\% faster than simple byte-sum/bitrate division). Conditioned on capture packet counts, this rule classifies discrete Linux slow-start steps without predicting OpenSSL chunking or non-Linux TCP stacks.

\section{Implementation and Experimental Methodology}\label{sec:setup}

\subsection{Gateway Extension (\texttt{\_tls\_o35}), Controls, and Evaluated Profiles}
We integrated OpenSSL~3.5.10 into the \texttt{tinyRTU} IEC~60870-5-104 master (TLS client) and outstation (TLS server) stack via a CPython C extension (\texttt{\_tls\_o35}) bound directly to TCP sockets (\texttt{SSL\_set\_fd}, \texttt{TCP\_NODELAY}). While the standalone \texttt{tinyRTU} defaults to a 10-s \texttt{handshake\_timeout}, the benchmark worker (\texttt{endpoint\_worker.py}) raises timeouts to 35~s so slow narrowband tests run to completion without timing out. All end-entity X.509 certificates include standard server/client authentication extensions and are validated against a locally generated Root (or Intermediate) CA trust anchor using \texttt{SSL\_CTX\_load\_verify\_locations()} and \texttt{SSL\_VERIFY\_PEER}. To isolate transport framing from application policy overhead, online revocation checks (CRL/OCSP) and IEC~62351-8 role OIDs are omitted; we refer to this setup as IEC~62351-3-style mTLS.

Across 15 baseline cipher profiles, we vary three TLS and PKI configuration controls to evaluate PKI hierarchy and transport mitigations:
\begin{itemize}[leftmargin=*,nosep]
    \item Certificate-chain depth: Contrasts a full-chain baseline carrying the endpoint's end-entity certificate and root (\texttt{with\_root}), a single-tier endpoint-only (\texttt{no\_root}) PKI omitting the trusted root (RFC~8446 \S4.4.2), and a two-tier hierarchy carrying end-entity plus Intermediate CA (\texttt{leaf + ICA}).
    \item Write coalescing (\texttt{TCP\_CORK}): Uses the Linux \texttt{TCP\_CORK} socket option during handshake writes so that outgoing bytes merge into full \gls{mss} packets before flushing before \texttt{STARTDT\_act}, removing partial-\gls{mss} tail packets.
    \item PSK session resumption: Enables TLS~1.3 Pre-Shared Key (PSK) reconnection using stateless session tickets (encrypted session credentials issued by the server and stored by the client so reconnects avoid server-side session RAM while skipping repeated \texttt{ML-DSA} certificates). Tickets are disabled by default, so baseline profiles always measure fresh full handshakes.
    \item Fifteen evaluated profiles: Spanning \texttt{plaintext}, TLS~1.2 \texttt{ECDHE} references (\texttt{0xc02f}/\texttt{0xc02b}), classical TLS~1.3 (\texttt{X25519} with RSA and ECDSA certificates), HNDL-safe hybrids (\texttt{X25519MLKEM768}, \texttt{SecP256r1MLKEM768} + ECDSA), hybrid + \texttt{ML-DSA-65}, and pure PQC Cat~1/2 (\texttt{c12}), Cat~3 (\texttt{l3}), and Cat~5 (\texttt{l5}), plus single-tier \texttt{no\_root} counterparts (listed in Table~\ref{tab:wire-wan-summary}).
\end{itemize}

\subsection{Testbeds, Scenario Matrix, and Statistical Protocol}
Emulated tests ran on an Intel Core Ultra~7~265H host in a Windows Subsystem for Linux~2 (WSL2) Ubuntu VM (Linux~6.6) across isolated namespaces (\texttt{ns\_master} $\leftrightarrow$ \texttt{ns\_bus01}) with NIC segmentation offloads disabled; embedded validation ran on a physical Raspberry Pi~3 Model~A+ (Cortex-A53 \texttt{aarch64}, Debian~13, Linux~6.18, Python~3.13.5) over 802.11 Wi-Fi (1,440-B \gls{mss}). Although the host laptop runs Windows, both emulated endpoints execute inside the WSL2 Ubuntu virtual machine under the Linux~6.6 kernel rather than the Windows TCP stack, and the Raspberry Pi runs Linux~6.18; hence, every test in both testbeds uses Linux TCP (Windows-hosted masters can differ in Flight~3 window accounting). Table~\ref{tab:exp-matrix-ieee} summarizes the scenario suites.

\begin{table}[t]
\centering
\caption{Summary of Emulated Namespace and Physical Hardware Scenarios\label{tab:exp-matrix-ieee}}
\setlength{\tabcolsep}{1.2pt}
\renewcommand{\arraystretch}{1.06}
\fontsize{5.7}{6.7}\selectfont
\begin{tabular*}{\columnwidth}{@{\extracolsep\fill}lll@{}}
\toprule
Scenario Group & Emulated / Physical Conditions & Samples ($N$) \\
\midrule
LAN \& multi-RTT WAN & 0/20/100~ms JF; 100+5 \& 300+15~ms jit & $N=50$--$100$ \\
Bandwidth-limited WAN & 100~ms + \texttt{netem} 1~Mbit/s, 64 \& 19.2~kbit/s & $N=30, 20, 3$ \\
2\% packet loss WAN & 100~ms JF Bernoulli \& GE (\texttt{p=1\%,r=49\%}) & $N=500$/regime \\
\texttt{IW} \& mitigation suites & \texttt{IW = 2/4/10/25} (32 cells); \texttt{ICA}/\texttt{CORK}/PSK & $N=15$; $N=20$ \\
Tunnel \gls{mss} \& mixed auth & 1,200--1,448-B \gls{mss}; Srv-\texttt{ML-DSA}/Cli-ECDSA & $N=20$/cell \\
Physical RPi~3~A+ & ARM CPU/RAM; Wi-Fi RTT; +90~ms WAN/64k & $N=6$--$100$ \\
\midrule
\multicolumn{3}{@{}p{\columnwidth}@{}}{\textit{Notes:} JF: jitter-free ($0$\,ms delay variation). jit: random delay jitter ($\pm 5$\,ms or $\pm 15$\,ms). GE: Gilbert--Elliott bursty loss. Samples ($N$): number of freshly established TCP+TLS connection trials repeated per profile (e.g., $N=50$ means 50 complete handshakes per suite; byte counts come from \texttt{.pcap} captures).} \\
\bottomrule
\end{tabular*}
\end{table}

 To quantify handshake variability without assuming Gaussian distributions, we compute 95\% percentile bootstrap confidence intervals (CIs) over repeated independent connection trials (randomly resampling the observed trials with replacement 10,000 times for baseline/loss sweeps and 5,000 times for targeted/RPi suites). Sample counts $N$ scale inversely with per-handshake duration and variance: slow narrowband runs are capped ($N=20$ at 64~kbit/s and $N=3$ at 19.2~kbit/s, where each handshake takes up to 19.51~s, reporting descriptive means only), deterministic jitter-free mitigation cells use $N=15$--$20$, and stochastic 2\% packet-loss sweeps use $N=500$ to capture rare timeout events. Under $N=500$ 2\% packet-loss trials, two artifacts distort conventional statistics: (a)~most clean trials finish within 1--2~ms of each other, making rank tests (Mann--Whitney) show tiny submillisecond shifts as statistically significant; and (b)~dropping either the TCP \texttt{SYN} or \texttt{SYN-ACK} (occurring in $1 - 0.98^2 = 3.96\%$ of 2\%-loss trials) forces a 1-s initial TCP retransmission timeout; because 3.96\% lies near the top 5\% tail, those timeout spikes fall on the 95th percentile (\texttt{p95}), making \texttt{p95} unstable across profiles. To avoid these distortions, we evaluated packet loss using \texttt{p90}/\texttt{p98} tail quantiles alongside bootstrap mean-difference CIs relative to classical ECDSA (where a CI spanning zero means no statistically detected difference at our $\sim\pm 30$-ms resolution, without proving formal equivalence), and archived all code, scripts (\texttt{-{}-save-raw-trials}), Lua dissectors, and \texttt{pcap} traces via the journal portal.

\section{Experimental Results}\label{sec:results}

\begin{table*}[t]
\centering
\caption{Baseline Wire Anatomy (1,448-B MSS) and Setup / To-STARTDT (\texttt{STDT}) Latencies Across Links (ms)\label{tab:wire-wan-summary}}
\setlength{\tabcolsep}{1.2pt}
\renewcommand{\arraystretch}{1.07}
\fontsize{6.1}{7.2}\selectfont
\begin{tabular*}{\textwidth}{@{\extracolsep\fill}llrrrrrrrrr@{}}
\toprule
 & & \multicolumn{3}{c}{Wire Anatomy (1,500-B MTU)} & \multicolumn{1}{c}{LAN (0\,ms)} & \multicolumn{2}{c}{100\,ms WAN ($N=50$)} & 300\,ms WAN & 1\,Mbit/s & 64\,kbit/s ($N=20$) \\
\cmidrule(lr){3-5}\cmidrule(lr){6-6}\cmidrule(lr){7-8}\cmidrule(lr){9-9}\cmidrule(lr){10-10}\cmidrule(lr){11-11}
Profile & TLS / Chain & C$\rightarrow$S (p/B) & S$\rightarrow$C (p/B) & HS Wire & Setup & Setup [95\% CI] & STDT & STDT & STDT & STDT \\
\midrule
\texttt{plaintext} & --- & 0 / 0\,B & 0 / 0\,B & 0\,B & 0.06 & 100.83 [100.7,100.9] & 201.56 & 600.19 & 203.96 & 253.18 \\
\texttt{tls12\_iec62351\_rsa} & 1.2 / L+R & 3 / 2,424 & 3 / 2,420 & 5,504\,B & 2.33 & 305.09 [304.6,305.7] & 406.24 & 1,208.21 & 451.15 & 1,284.27 \\
\texttt{tls12\_iec62351\_ecdsa} & 1.2 / L+R & 2 / 1,458 & 2 / 1,455 & 3,309\,B & 1.35 & 304.49 [303.9,305.2] & 405.63 & 1,205.60 & 434.27 & 878.11 \\
\texttt{tls13\_classical\_rsa} & 1.3 / L+R & 3 / 2,149 & 2 / 2,524 & 5,267\,B & 2.16 & 204.40 [203.9,205.0] & 305.06 & 909.21 & 347.26 & 1,010.20 \\
\texttt{tls13\_classical\_ecdsa} & 1.3 / L+R & 2 / 1,157 & 2 / 1,558 & 3,177\,B & 1.17 & 203.55 [203.0,204.4] & 304.24 & 910.69 & 330.18 & 767.57 \\
\texttt{tls13\_hybrid\_ecdsa} & 1.3 / L+R & 2 / 2,334 & 2 / 2,646 & 5,442\,B & 1.50 & 203.34 [202.9,203.9] & 304.10 & 906.80 & 349.03 & 1,049.43 \\
\texttt{tls13\_hybrid\_p256\_ecdsa} & 1.3 / L+R & 2 / 2,366 & 2 / 2,680 & 5,508\,B & 1.41 & 203.37 [202.8,204.1] & 304.16 & 906.98 & 349.51 & 1,056.89 \\
\texttt{tls13\_pqc\_c12} & 1.3 / L+R & 9 / 11,479 & 9 / 11,824 & 25,349\,B & 1.80 & 203.46 [203.3,203.7] & 304.08 & 926.52 & 501.94 & 3,472.34 \\
\texttt{tls13\_pqc\_c12\_noroot} & 1.3 / 1-tier & 6 / 7,675 & 6 / 7,734 & 16,795\,B & 1.71 & 203.48 [203.1,203.9] & 304.06 & 922.21 & 436.06 & 2,415.05 \\
\texttt{tls13\_hybrid\_mldsa65} & 1.3 / L+R & 12 / 15,853 & 12 / 16,123 & 34,682\,B & 2.81 & 304.92 [304.4,305.5] & 505.59 & 1,480.23 & 590.67 & 4,568.45 \\
\texttt{tls13\_hybrid\_mldsa65\_noroot} & 1.3 / 1-tier & 8 / 10,517 & 8 / 10,504 & 22,869\,B & 2.42 & 203.97 [203.5,204.5] & 304.67 & 924.46 & 483.09 & 3,154.59 \\
\texttt{tls13\_pqc\_l3} & 1.3 / L+R & 12 / 15,821 & 12 / 16,091 & 34,420\,B & 2.27 & 304.46 [304.1,304.8] & 504.85 & 1,477.64 & 589.98 & 4,561.77 \\
\texttt{tls13\_pqc\_l3\_noroot} & 1.3 / 1-tier & 8 / 10,485 & 8 / 10,472 & 22,805\,B & 2.46 & 204.07 [203.7,204.5] & 304.76 & 923.32 & 482.58 & 3,148.14 \\
\texttt{tls13\_pqc\_l5} & 1.3 / L+R & 18 / 21,424 & 17 / 21,805 & 46,727\,B & 3.20 & 305.42 [304.8,306.2] & 506.30 & 1,497.31 & 681.89 & 6,062.70 \\
\texttt{tls13\_pqc\_l5\_noroot} & 1.3 / 1-tier & 12 / 14,154 & 12 / 14,228 & 31,088\,B & 2.28 & 304.08 [303.8,304.4] & 504.25 & 1,468.14 & 575.42 & 4,132.30 \\
\midrule
\multicolumn{11}{@{}p{\textwidth}@{}}{\textit{Notes:} L+R=End-entity+Root; 1-tier=single-tier \texttt{no\_root}. C$\rightarrow$S / S$\rightarrow$C (p/B): packets / TLS payload bytes per direction; HS Wire: total handshake Ethernet B. Setup: time from \texttt{SYN} to \texttt{SSL\_connect()} (ms); STDT: \texttt{To-STARTDT} (\texttt{SYN} to \texttt{STARTDT\_CON}). All WAN columns use 100~ms latency base RTT unless noted (300~ms). \texttt{C\_SC\_NA\_1} command RTTs stay 0.09--0.14\,ms (LAN) / 100.79--101.03\,ms (WAN); GI Burst~2 emits 24 writes (424\,B / 952\,B wire). 19.2\,kbit/s \texttt{STDT} ($N=3$): 1.86\,s (\texttt{ECDSA}), 2.79\,s (\texttt{hyb}), 9.79\,s (\texttt{l3\_noroot}), 14.52\,s (\texttt{l3}), 19.51\,s (\texttt{l5}).} \\
\bottomrule
\end{tabular*}
\end{table*}

\subsection{Wire-Level Handshake Overhead and Steady-State Telemetry}\label{sec:wire-anatomy}
\begin{figure*}[t]
    \centering
    \includegraphics[width=0.84\textwidth]{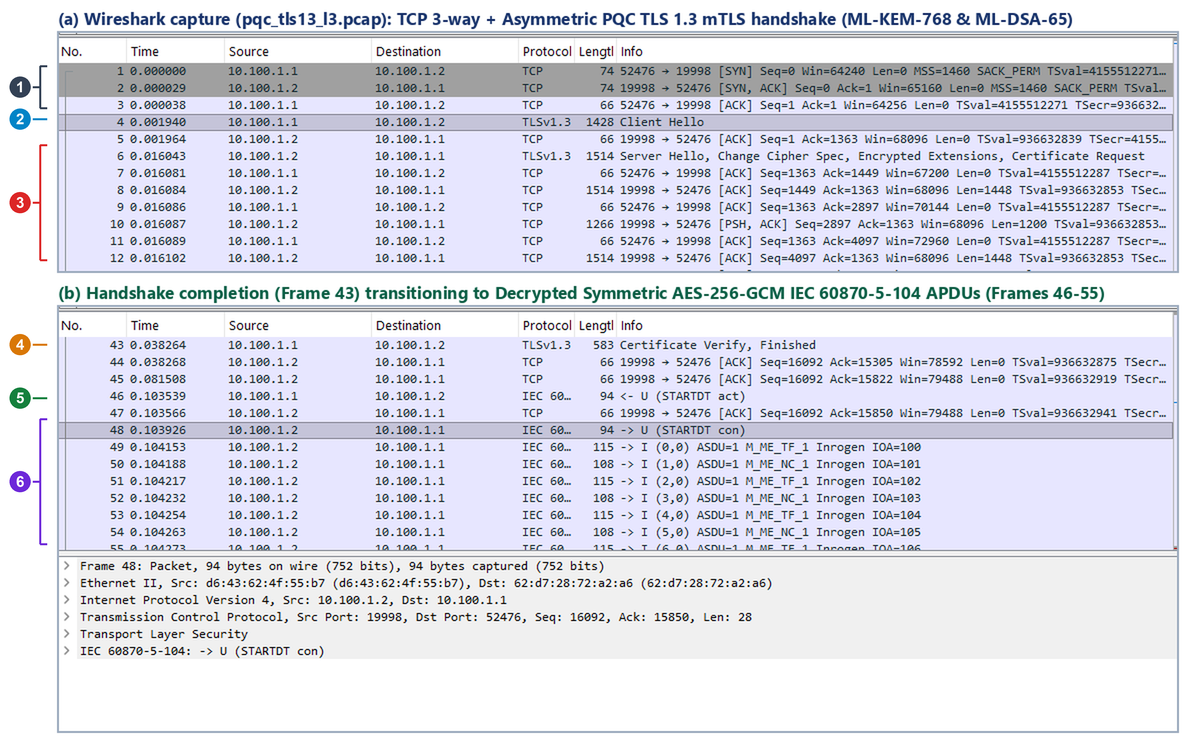}
    \caption{Wireshark~4.6.3 inspection of \texttt{tls13\_pqc\_l3} with numbered step markers \ding{182}--\ding{187} cross-referenced to Fig.~\ref{fig:tls-mechanics}: (a)~TCP setup (\ding{182}), \texttt{ML-KEM-768} \texttt{ClientHello} (\ding{183}, 1,428~B), and fragmented \texttt{ML-DSA-65} server flight (\ding{184}); (b)~client auth completion (\ding{185}) and encrypted \texttt{AES-256-GCM} \texttt{STARTDT\_act}/\texttt{con} + IEC 104 dialog (GI) (\ding{186}--\ding{187}).}
    \label{fig:pqc-wireshark}
\end{figure*}

Table~\ref{tab:wire-wan-summary} compares wire sizes and setup latencies across all 15 baseline profiles defined in Section~\ref{sec:setup}:
\begin{itemize}[leftmargin=*,nosep]
    \item Hybrid KEMs vs.\ \texttt{ML-DSA} payload expansion: Upgrading \texttt{X25519} to hybrid \texttt{X25519MLKEM768} or \texttt{SecP256r1MLKEM768} adds only $\sim$1.1--1.2~kB per direction and finishes in a single WAN exchange (203.34--203.37 vs.\ 203.55~ms \texttt{Setup}). Conversely, \texttt{ML-DSA} certificates inflate total handshake bytes $3.1$--$8.7\times$ beyond hybrid ECDSA ($+5.1$ to $+19.2$~kB/direction).
    \item Certificate compression (RFC~8879) asymmetry: Although both peers advertise \texttt{zlib} compression (\texttt{0x001b}), our default OpenSSL~3.5.10 build leaves the server \texttt{certificate} uncompressed (11,353~B on \texttt{pqc\_l3}) and compresses only the client chain (saving 1.0--3.0\% total). Adding a hybrid \texttt{X25519} share alongside \texttt{ML-DSA-65} adds only 262~B (34,682 vs.\ 34,420~B).
    \item Integrity \& Phase~2 invariance (Fig.~\ref{fig:pqc-wireshark}): Wireshark tracing of \texttt{tls13\_pqc\_l3} confirms zero unencrypted \texttt{0x68} bytes across steps \ding{182}--\ding{187} and byte-exact decryption (14 \texttt{C$\rightarrow$S} / 42 \texttt{S$\rightarrow$C} APDUs). Steady-state \texttt{C\_SC\_NA\_1} command RTTs stay invariant across ciphers (0.09--0.14~ms LAN; 100.79--101.03~ms WAN), while unbatched 24-write General Interrogation bursts add $+528$~B of TLS headers ($\sim$66~ms at 64~kbit/s, favoring ASDU batching).
\end{itemize}

\begin{figure*}[t]
    \centering
    \includegraphics[width=0.82\textwidth]{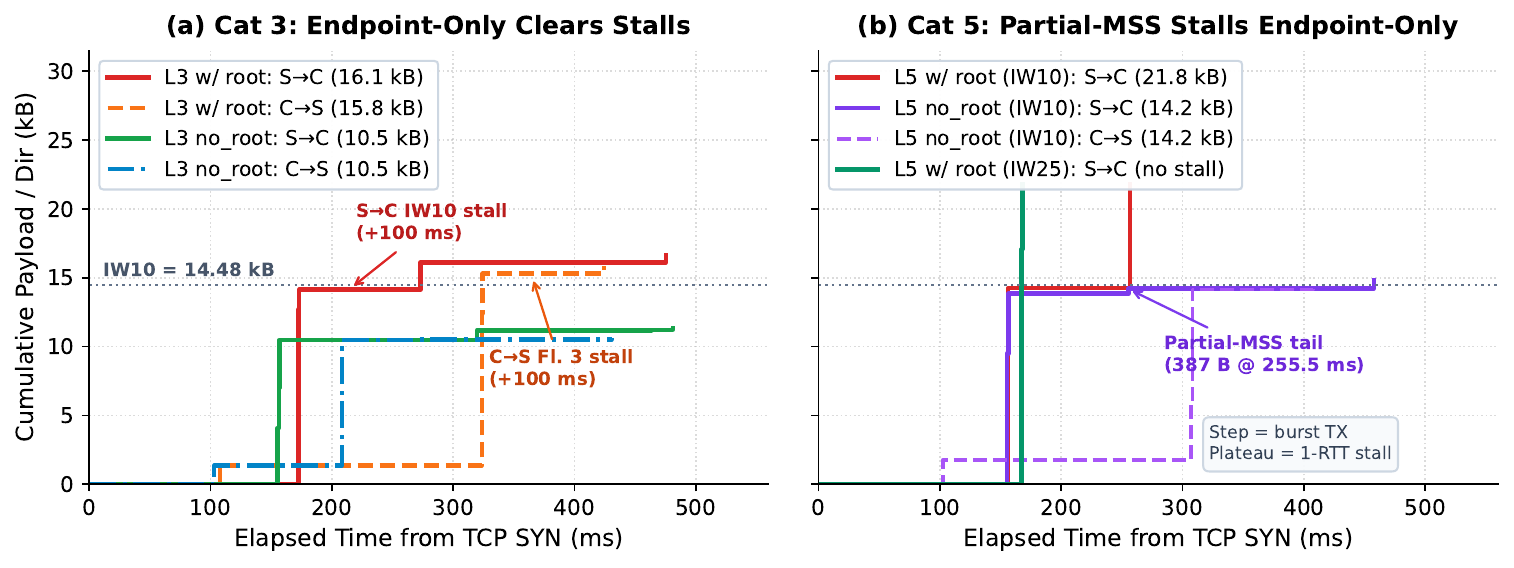}
    \caption{Cumulative 100-ms WAN TCP traces: (a)~Cat~3 full-chain (\texttt{pqc\_l3}) stalls both server \texttt{S$\rightarrow$C} and client \texttt{C$\rightarrow$S} Flight~3 ($+200$~ms), while single-tier \texttt{no\_root} eliminates both stalls; (b)~Cat~5 single-tier \texttt{no\_root} (14,228~B) still stalls on partial-\gls{mss} OpenSSL writes at $t=255.5$~ms, whereas \texttt{IW25} (or \texttt{TCP\_CORK}) clears it.}
    \label{fig:pqc-iw10}
\end{figure*}

\subsection{Congestion 
Window Stalls, Chain Depth, Coalescing, PSK, Multi-IW}\label{sec:stalls-mitigations}
When authentication flights exceed \texttt{IW10}, handshake latency jumps in discrete RTT multiples governed by PKI hierarchy, Linux segmentation, and \texttt{IW} (Fig.~\ref{fig:pqc-iw10}, Tables~\ref{tab:mitigation-iw}--\ref{tab:mss-mixed-ablations}):
\begin{itemize}[leftmargin=*,nosep]
    \item Single-tier (\texttt{no\_root}) vs.\ two-tier (\texttt{leaf + ICA}): A single-tier Cat~3 handshake (\texttt{l3\_noroot}, 8~segments/direction) clears \texttt{IW10} with zero stalls (204.07~ms \texttt{Setup} / 304.76~ms \texttt{To-STARTDT}). Adding one intermediate CA (\texttt{l3\_ica\_noroot}) expands both flights to 12 segments and injects $+100$-ms stalls into Flight~2 and Flight~3 (503.53~ms), whereas Cat~2 \texttt{c12\_ica\_noroot} fits in 9 segments/direction with zero stalls (304.17~ms).
    \item Partial-MSS writes \& \texttt{TCP\_CORK}: Although Cat~5 single-tier \texttt{pqc\_l5\_noroot} (14,228~B \texttt{S$\rightarrow$C}) sits below 14,480~B, uncoalesced OpenSSL writes emit 12 segments/direction and trigger dual-direction stalls (504.25~ms; Fig.~\ref{fig:pqc-iw10}b). Toggling Linux \texttt{TCP\_CORK} across handshake writes in \texttt{\_tls\_o35.c} packs Flight~2 into 10 segments, removing both stalls (304.86~ms, $-198.31$~ms) with just 252~B of margin remaining at 1,448-B \gls{mss}.
    \item PSK resumption (\texttt{psk\_dhe\_ke}): Targeted resumption achieved 20/20 session reuse on single-tier chains (301.99--303.25~ms), using \texttt{psk\_dhe\_ke} to keep fresh \texttt{ML-KEM} exchange while skipping \texttt{ML-DSA} certificates. Because OpenSSL embeds serialized peer certificates inside \texttt{NewSessionTicket}s, resumed \texttt{ClientHello} frames grow to 7,381--9,717~B (6--8 segments that still stall at \texttt{IW = 2/4}); two-tier \texttt{leaf + ICA} PSK, key rotation, and revocation were not tested.
    \item Why stalls track TCP window size (Table~\ref{tab:mitigation-iw}): To verify that these latency jumps are caused by TCP window limits rather than handshake computation, we repeated eight profiles across four initial window sizes (\texttt{IW = 2, 4, 10, 25}). Across all 32 tests, captured packet counts predicted every extra stall RTT with zero step errors (within 4--5~ms of average noise): shrinking the window to \texttt{IW = 2/4} created extra stalls even on smaller chains, whereas raising it to \texttt{IW25} eliminated all congestion stalls up to Cat~5.
    \item IPsec/GRE-representative tunnel \gls{mss} sweep (1,200--1,448~B): Lowering the \texttt{veth} MTU from 1,500 to 1,252~B (Table~\ref{tab:mss-mixed-ablations}) breaks \texttt{pqc\_l5\_noroot\_cork}'s 252-B margin, causing a server stall at 1,400-B \gls{mss} (403.22~ms) and dual-direction stalls at 1,360-B \gls{mss} (505.39~ms). Single-tier Cat~3 stays stall-free down to 1,200-B \gls{mss} (303.5--305.4~ms) with zero Flight~2 segment headroom left for extra extensions, whereas classical and hybrid ECDSA remain stall-free throughout (302.5--303.6~ms).
    \item One-sided PQC certificate tests (Table~\ref{tab:mss-mixed-ablations}): To prove which endpoint causes each stall, we place \texttt{ML-DSA} on only one side while keeping the others on classical ECDSA. Under two-tier \texttt{leaf + ICA}, putting \texttt{ML-DSA-65} only on the RTU (server) stalls server Flight~2 by $+100$~ms while keeping client Flight~3 stall-free (404.45~ms total, saving 99.43~ms vs.\ bilateral \texttt{ML-DSA}). Conversely, putting \texttt{ML-DSA-65} only on the master (client) leaves server \texttt{Setup} unpenalized (203.79~ms) and moves the $+100$~ms stall solely into client Flight~3 (403.88~ms). Using endpoint-only (\texttt{no\_root}) RTU certificates with ECDSA on the master runs stall-free at Cat~3 (303.19~ms), and adding \texttt{TCP\_CORK} clears the uncoalesced Cat~5 RTU stall (303.64~ms).
\end{itemize}

\begin{table*}[t]
\centering
\caption{PKI Hierarchy, \texttt{TCP\_CORK}, PSK Resumption, and Multi-IW Slow-Start Consistency \texttt{Pred\,$(R_2,R_3)$/Meas} (100\,ms WAN, ms). Reading \texttt{Pred/Meas}: e.g., \texttt{700(3,3)/704.83} means 700\,ms predicted RTTs (3 Flight-2 turns, 3 Flight-3 turns) vs.\ 704.83\,ms measured.\label{tab:mitigation-iw}}
\setlength{\tabcolsep}{1.3pt}
\renewcommand{\arraystretch}{1.07}
\fontsize{6.6}{7.7}\selectfont
\begin{tabular*}{\textwidth}{@{\extracolsep\fill}llrrrrrr@{}}
\toprule
Variant / Profile & PKI / Mitigation & C$\rightarrow$S / S$\rightarrow$C (p) & WAN Setup & WAN STDT & IW = 2 Pred/Meas & IW = 4 Pred/Meas & IW = 25 Pred/Meas \\
\midrule
\texttt{tls13\_classical\_ecdsa} & L+R (Baseline) & 2 / 2 & 203.55 & 304.24 & 300(1,1)/304.29 & 300(1,1)/303.99 & 300(1,1)/303.75 \\
\texttt{tls13\_hybrid\_ecdsa} & L+R (HNDL-safe) & 2 / 2 & 203.34 & 304.10 & 300(1,1)/303.63 & 300(1,1)/304.35 & 300(1,1)/303.86 \\
\texttt{tls13\_pqc\_c12\_ica\_noroot}\textsuperscript{a} & Two-tier (\texttt{leaf + ICA}) & 9 / 9 & 203.63 & 304.17 & --- & --- & --- \\
\texttt{tls13\_pqc\_l3\_noroot} & Single-tier (\texttt{no\_root}) & 8 / 8 & 204.07 & 304.76 & 700(3,3)/704.83 & 500(2,2)/505.12 & 300(1,1)/305.49 \\
\texttt{tls13\_pqc\_l3\_ica\_noroot}\textsuperscript{a} & Two-tier (\texttt{leaf + ICA}) & 12 / 12 & 303.83 & 503.53 & --- & --- & --- \\
\texttt{tls13\_pqc\_l3} & Controlled L+R & 12 / 12 & 304.46 & 504.85 & 700(3,3)/704.41 & 500(2,2)/505.80 & 300(1,1)/304.80 \\
\texttt{tls13\_pqc\_l5\_noroot} & Single-tier (uncoalesced) & 12 / 12 & 304.08 & 504.25 & 600(3,2)/605.75 & 500(2,2)/505.34 & 300(1,1)/304.44 \\
\texttt{tls13\_pqc\_l5\_noroot\_cork}\textsuperscript{a} & Single-tier + \texttt{TCP\_CORK} & 11/10 & 204.27 & 304.86 & --- & --- & --- \\
\texttt{tls13\_pqc\_l5} & Controlled L+R & 18 / 17 & 305.42 & 506.30 & 800(4,3)/806.12 & 700(3,3)/705.12 & 300(1,1)/305.40 \\
\texttt{tls13\_pqc\_l3\_psk} / \texttt{hyb} / \texttt{l5\_psk}\textsuperscript{a} & \texttt{psk\_dhe\_ke} (20/20) & 7/6 -- 8/8 & 201.6--202.4 & 302.0--303.3 & --- & --- & --- \\
\midrule
\multicolumn{8}{@{}p{\textwidth}@{}}{\textit{Notes:} Baseline rows match Table~\ref{tab:wire-wan-summary} (\texttt{STDT = To-STARTDT}; \texttt{IW = 2/4/25} at $N=15$/cell). \textsuperscript{a}Marks targeted $N=20$ runs vs.\ same-campaign controls (\texttt{tls13\_classical\_ecdsa} = $202.76 / 303.25$\,ms; uncoalesced \texttt{pqc\_l5\_noroot\_ctrl} = $303.98 / 503.17$\,ms, $-198.31$\,ms with \texttt{TCP\_CORK}).} \\
\bottomrule
\end{tabular*}
\end{table*}

\begin{table*}[t]
\centering
\caption{IPsec/GRE-Representative MSS Sweep (1,200--1,448\,B) and Mixed-Authentication Ablations on 100\,ms JF WAN ($N=20$/cell, ms)\label{tab:mss-mixed-ablations}}
\setlength{\tabcolsep}{1.2pt}
\renewcommand{\arraystretch}{1.07}
\fontsize{6.3}{7.4}\selectfont
\begin{tabular*}{\textwidth}{@{\extracolsep\fill}llrrrrl@{}}
\toprule
Experiment / Configuration & Scope / MSS (B) & C$\rightarrow$S / S$\rightarrow$C (p) & HS Wire (B) & Setup (ms) & To-STARTDT (ms) & IW10 Stall Diagnosis \\
\midrule
\texttt{tls13\_pqc\_l3\_noroot} & 1,448 / 1,400\,B & 8 / 8 & 22,805 & 208.73 / 209.07\textsuperscript{a} & 309.22 / 309.50\textsuperscript{a} & None (med 203.4 / 303.8--304.0\,ms) \\
\texttt{tls13\_pqc\_l3\_noroot} & 1,360 / 1,280 / 1,200\,B & 11 / 10 & 23,399 & 203.15--204.82 & 303.51--305.38 & None (2p \texttt{CH} + 9p Fl.\,3; 10p Fl.\,2) \\
\texttt{tls13\_pqc\_l5\_noroot\_cork} & 1,448\,B (\texttt{IW10} = 14,480) & 11 / 10 & 30,692 & 205.01 & 305.65 & None (252\,B margin below \texttt{IW10}) \\
\texttt{tls13\_pqc\_l5\_noroot\_cork} & 1,400\,B (\texttt{IW10} = 14,000) & 11 / 11 & 30,890 & 302.73 & 403.22 & S$\rightarrow$C Flight~2 only (+100\,ms) \\
\texttt{tls13\_pqc\_l5\_noroot\_cork} & 1,360 / 1,280 / 1,200\,B & 12/11 -- 13/12 & 30,956--31,154 & 304.43--305.16 & 504.53--505.39 & Dual-dir CORK break (+200\,ms) \\
\midrule
\texttt{tls13\_classical\_ecdsa} (Ctrl) & Mixed ref., 1,448\,B & 2 / 2 & 3,179 & 202.88 & 303.57 & None (baseline control) \\
\texttt{mixed\_hyb\_srv\_mldsa65\_cli\_ecdsa} & Srv \texttt{l3\_noroot} / Cli \texttt{ECDSA} & 2 / 8 & 13,874 & 202.76 & 303.19 & None (hybrid HNDL-safe endpoint PKI) \\
\texttt{mixed\_pqc\_srv\_mldsa65\_ica\_cli\_ecdsa} & Srv \texttt{l3\_ica} / Cli \texttt{ECDSA} & 2 / 12 & 19,703 & 303.80 & 404.45 & Flight~2 only ($-99.43$\,ms vs.\ bilat.) \\
\texttt{mixed\_pqc\_srv\_ecdsa\_cli\_mldsa65\_ica} & Srv \texttt{ECDSA} / Cli \texttt{l3\_ica} & 12 / 2 & 19,361 & 203.79 & 403.88 & Flight~3 only (\texttt{Setup} unpenalized) \\
\texttt{mixed\_pqc\_srv\_mldsa87\_cli\_ecdsa} & Srv \texttt{l5\_noroot} / Cli \texttt{ECDSA} & 3 / 12 & 18,612 & 301.95 & 402.34 & Flight~2 uncoalesced S$\rightarrow$C stall \\
\texttt{mixed\_pqc\_srv\_mldsa87\_cli\_ecdsa\_cork} & Same + \texttt{TCP\_CORK} & 3 / 10 & 18,347 & 203.23 & 303.64 & None (\texttt{CORK} clears Fl.\,2, $-98.70$\,ms) \\
\texttt{bilat\_pqc\_l3\_ica\_noroot} / \texttt{l5\_noroot} & bilateral controls, 1,448\,B & 12 / 12 & 34,667 / 31,022 & 303.65 / 302.51 & 503.88 / 501.99 & Dual-dir (+200\,ms) controls \\
\midrule
\multicolumn{7}{@{}p{\textwidth}@{}}{\textit{Notes:} Across the 5-MSS sweep, \texttt{tls13\_classical\_ecdsa} (302.46--303.11\,ms) and \texttt{tls13\_hybrid\_ecdsa} (302.57--303.61\,ms) incur 0 stalls, while uncoalesced \texttt{pqc\_l5\_noroot} remains stalled at 502.59--503.71\,ms; with 52\,B IPv4+TCP+TS headers, \gls{mtu}=\gls{mss}+52\,B (1,400\,B \gls{mss}=1,452\,B \gls{mtu}). \texttt{bilat\_pqc\_l3\_ica\_noroot} matches Table~\ref{tab:mitigation-iw} in a separate $N=20$ campaign ($\sim$0.3\,ms variance). \textsuperscript{a}One WSL2 outlier raises mean at 1,448/1,400\,B (medians 203.41/303.75, 203.48/303.98\,ms).} \\
\bottomrule
\end{tabular*}
\end{table*}

\subsection{Narrowband Serialization, $N=500$ Loss, and ARM Validation}\label{sec:bw-loss-arm}
Multi-RTT scaling and narrowband serialization (Table~\ref{tab:wire-wan-summary}): Handshake latency scales proportionally with propagation delay from 20~ms (42.34--104.56~ms) up to 300~ms (where 15~ms jitter lifts nonstalling \texttt{c12} and \texttt{l3\_noroot} means by 12--16~ms above ECDSA). When link bitrates drop via the \texttt{tc netem}, the hybrid ECDSA remains lightweight at 1~Mbit/s ($+18.85$~ms, $+5.7\%$) but adds $+281.86$~ms ($+36.7\%$) at 64~kbit/s ($N=20$). Full \texttt{ML-DSA} handshakes surge to 3.15--6.06~s at 64~kbit/s (with zero retransmissions inside \texttt{netem}'s 1,000-packet queue; bidirectional flight overlap explains why measured 6,062.70~ms for \texttt{pqc\_l5} stays slightly below the 6,406-ms pure additive bound). Preliminary $N=3$ checks at 19.2~kbit/s reach 9.79~s (\texttt{l3\_noroot}) to 19.51~s (\texttt{l5}), completing only because our worker raises the handshake watchdog to 35~s above \texttt{tinyRTU}'s 10-s default (illustratively projecting $\sim$39~s at 9.6~kbit/s).

Packet-loss sweeps ($N=500$ at 2\% loss, Table~\ref{tab:loss-arm-summary}): We run 2\% Bernoulli and Gilbert--Elliott (bursty) loss without delay jitter so reordering does not mask loss effects (a 10-ms jitter check produced 47 out-of-order packets on \texttt{pqc\_l5}). Sending more packets raises drop risk: 3-packet handshakes (ECDSA/hybrid) lose a pre-\texttt{Setup} packet in only 5.9\% of trials (\texttt{p90} = 205--206~ms), whereas 9-packet \texttt{pqc\_l3\_noroot} is hit in 16.6\% of trials (\texttt{p90} = 347~ms, yielding a $+18.2$-ms average rise whose CI $[-11,+48]$~ms still spans zero). On average, hybrid ECDSA causes no practical mean penalty relative to classical ECDSA (CIs cross zero within our $\sim\pm 30$-ms sensitivity; a $p_{\text{Holm}}=0.025$ rank signal reflects 1-ms clustering among lossless runs). In contrast, profiles that already stall under \texttt{IW10} (\texttt{l3}, \texttt{l5}) compound stall with retransmissions, adding $+92.6$ to $+146.1$~ms on average (\texttt{p90} = 404--535~ms; \texttt{p98} = 1.22--1.33~s from 1-s \texttt{SYN} timeouts).

\begin{figure*}[t]
    \centering
    \includegraphics[width=0.78\textwidth]{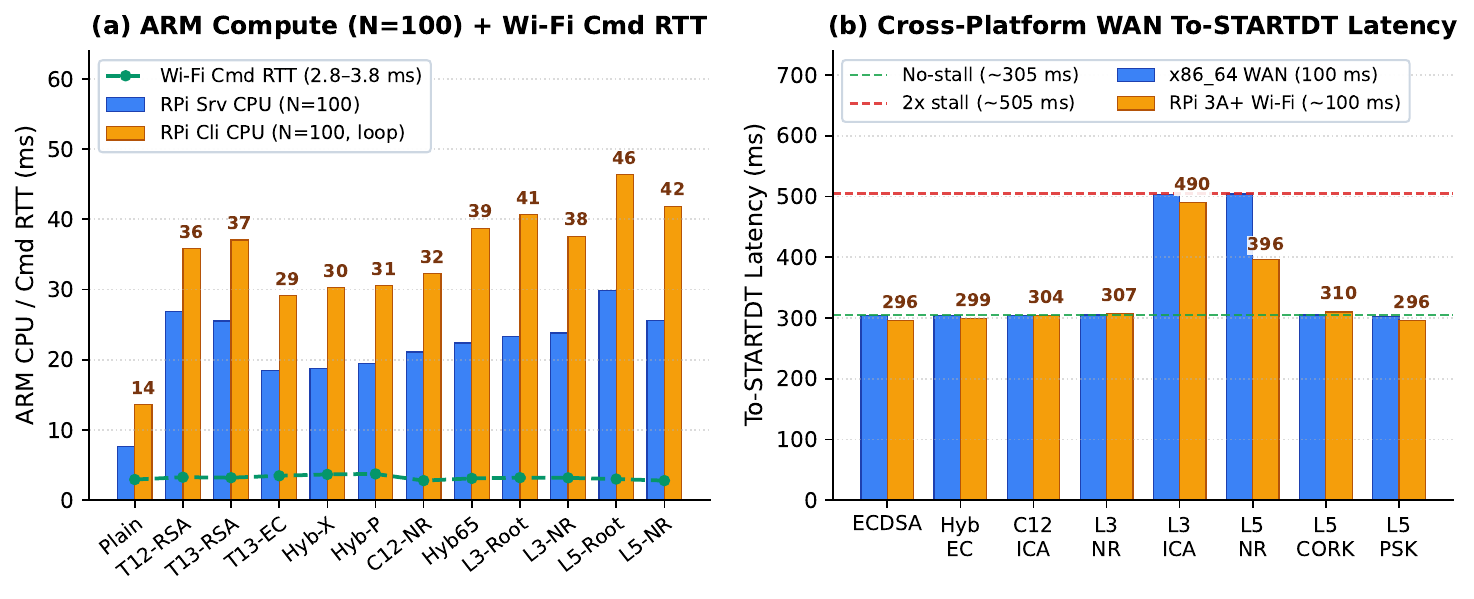}
    \caption{Raspberry Pi~3 Model~A+ (\texttt{aarch64}) vs.\ x86\_64 comparison: (a)~$N=100$ ARM Cortex-A53 server and loopback client session CPU times alongside Wi-Fi command RTTs ($N=50$); (b)~$\sim$100~ms jitter-free WAN \texttt{To-STARTDT} latency showing two-tier \texttt{ICA} stall return, the 1,440-B MSS \texttt{l5\_noroot} split, and stall elimination under \texttt{TCP\_CORK} and PSK resumption.}
    \label{fig:pqc-rpi-comparison}
\end{figure*}

Physical Raspberry Pi~3~A+ validation (Table~\ref{tab:loss-arm-summary}, Fig.~\ref{fig:pqc-rpi-comparison}): Over native 802.11 Wi-Fi, Cat~5 \texttt{ML-DSA} handshakes take 18.62--22.61~ms ($1.8$--$2.2\times$ TLS~1.3 ECDSA at 10.23~ms, yet faster than TLS~1.2 RSA at 28.84~ms), peak server RAM (\texttt{VmHWM}) stays 23.84--24.25~MiB (dominated by Python~3.13 + OpenSSL), and PSK halves Wi-Fi handshake time to 9.75--11.36~ms ($N=20$). Notably, the RPi's 1,440-B Wi-Fi \gls{mss} puts \texttt{pqc\_l5\_noroot} at 11 \texttt{C$\rightarrow$S}/12 \texttt{S$\rightarrow$C} segments, causing a server-only stall (395.95~ms; Fig.~\ref{fig:pqc-rpi-comparison}b) that \texttt{TCP\_CORK} removes ($-89.8$~ms to 309.83~ms, $N=12$), alongside a two-tier \texttt{ICA} stall return (489.62~ms on \texttt{l3\_ica\_noroot}). Complementary physical 64~kbit/s RPi egress measurements ($N=6$) appear in Table~\ref{tab:loss-arm-summary} notes for cross-platform context rather than direct namespace replication.

\begin{table*}[t]
\centering
\caption{Dual Campaign Summary in ms (Left: x86\_64 2\% Loss Resilience at $N=500$, 100\,ms WAN; Right: Physical Raspberry Pi~3~A+ \texttt{aarch64} Prototype)\label{tab:loss-arm-summary}}
\setlength{\tabcolsep}{1.1pt}
\renewcommand{\arraystretch}{1.07}
\fontsize{6.3}{7.4}\selectfont
\begin{tabular*}{\textwidth}{@{\extracolsep\fill}lrrrr@{\hspace{5pt}}|@{\hspace{5pt}}rrrrr@{}}
\toprule
 & \multicolumn{4}{c@{\hspace{5pt}}|@{\hspace{5pt}}}{x86\_64 2\% Loss ($N=500$, Mean $\Delta$ vs.\ ECDSA [95\% CI])} & \multicolumn{5}{c}{Physical RPi 3A+ (\texttt{wlan0}, 1,440-B MSS)} \\
\cmidrule(lr){2-5}\cmidrule(lr){6-10}
Profile & Bern.\ Setup & $\Delta$ [Diff CI] & Burst Setup & $\Delta$ [Diff CI] & Wi-Fi HS & Wi-Fi Setup (IQR) & WAN STDT & Srv/Cli CPU & Cli RSS \\
\midrule
\texttt{plaintext} & 135.2 & -127.4[-153,-101] & 157.8 & -130.6[-193,-79] & 0.00 & 5.79(1.4) & 192.07 & 7.6 / 13.6 & 26.0\,MiB \\
\texttt{tls12\_iec62351\_rsa} & 370.6 & +108.0[+81,+136] & 410.4 & +122.0[+51,+192] & 28.84 & 31.87(6.6) & 451.55 & 26.9 / 35.8 & 37.6\,MiB \\
\texttt{tls12\_iec62351\_ecdsa} & 378.3 & +115.7[+85,+148] & 383.2 & +94.8[+33,+146] & 19.74 & 23.47(7.2) & 392.89 & --- / --- & --- \\
\texttt{tls13\_classical\_rsa} & 265.5 & +2.9[-26,+34] & 282.8 & -5.6[-74,+59] & 17.81 & 20.87(4.1) & 309.17 & 25.5 / 37.0 & 38.3\,MiB \\
\texttt{tls13\_classical\_ecdsa} & 262.5 & --- (Ref.) & 288.4 & --- (Ref.) & 10.23 & 13.62(4.5) & 295.58 & 18.5 / 29.1 & 38.3\,MiB \\
\texttt{tls13\_hybrid\_ecdsa} & 251.5 & -11.1[-38,+16] & 271.7 & -16.8[-78,+33] & 11.58 & 14.65(3.2) & 299.24 & 18.7 / 30.2 & 39.1\,MiB \\
\texttt{tls13\_hybrid\_p256\_ecdsa} & 248.7 & -13.9[-40,+12] & 256.0 & -32.4[-91,+15] & 12.50 & 15.72(4.2) & 296.47 & 19.5 / 30.5 & 39.3\,MiB \\
\texttt{tls13\_pqc\_c12} & 271.4 & +8.8[-20,+38] & 272.5 & -15.9[-78,+37] & 14.01 & 17.38(5.3) & 304.34 & --- / --- & --- \\
\texttt{tls13\_pqc\_c12\_noroot} & 277.8 & +15.3[-14,+46] & 298.6 & +10.2[-57,+77] & 14.42 & 17.61(6.9) & 303.13 & 21.1 / 32.2 & 41.9\,MiB \\
\texttt{tls13\_hybrid\_mldsa65} & 358.0 & +95.5[+67,+125] & 434.5 & +146.1[+71,+221] & 18.57 & 21.62(6.5) & 486.97 & 23.8 / 39.7 & 46.6\,MiB \\
\texttt{tls13\_hybrid\_mldsa65\_noroot} & 273.9 & +11.4[-17,+41] & 304.9 & +16.4[-51,+76] & 19.38 & 23.06(7.6) & 311.23 & 22.4 / 38.7 & 44.4\,MiB \\
\texttt{tls13\_pqc\_l3} & 355.2 & +92.6[+66,+120] & 411.1 & +122.6[+49,+197] & 19.54 & 23.09(5.7) & 485.51 & 23.3 / 40.6 & 46.5\,MiB \\
\texttt{tls13\_pqc\_l3\_noroot} & 280.8 & +18.2[-11,+48] & 268.8 & -19.6[-80,+29] & 19.20 & 22.34(6.8) & 306.76 & 23.8 / 37.6 & 44.5\,MiB \\
\texttt{tls13\_pqc\_l5\_noroot} & 363.8 & +101.2[+74,+129] & 372.2 & +83.8[+22,+135] & 18.62 & 21.81(9.1) & 395.95 & 25.6 / 41.9 & 47.6\,MiB \\
\texttt{tls13\_pqc\_l5} & 392.9 & +130.4[+100,+161] & 424.2 & +135.8[+62,+209] & 22.61 & 25.80(8.7) & 497.64 & 29.9 / 46.4 & 50.1\,MiB \\
\midrule
\multicolumn{10}{@{}p{\textwidth}@{}}{\textit{Notes:} Wi-Fi Setup (IQR) parentheses list interquartile range; 95\% CIs (\texttt{STDT = To-STARTDT}; HS = TLS handshake) are archived online. Server \texttt{VmHWM} stays 23.84--24.25\,MiB (\texttt{tls12\_ecdsa} and \texttt{pqc\_c12} omitted in $N=100$ ARM subset). Targeted RPi ($N=12$--$20$): \texttt{l3\_ica\_noroot} = 293.64 / 489.62\,ms; \texttt{l5\_noroot\_ctrl} = 296.37 / 399.68\,ms $\rightarrow$ \texttt{\_cork} = 208.30 / 309.83\,ms ($-89.8$\,ms STDT); Wi-Fi PSK HS = 9.75--11.36\,ms ($N=20$). Complementary 64\,kbit/s RPi egress ($N=6$): 426.8 (\texttt{ECDSA}), 565.7 (hybrid), 1,587.0 (\texttt{l3\_noroot}), 2,345.5 (\texttt{l3}), 3,089.1\,ms (\texttt{l5}).} \\
\bottomrule
\end{tabular*}
\end{table*}

\section{Discussion, Threats to Validity \& Roadmap}\label{sec:discussion}
Table~\ref{tab:mitigation-comparison} synthesizes deployment trade-offs across CA hierarchy, asymmetric authentication, socket coalescing, resumption, and link budgets.

Certificate hierarchy and mixed authentication: Because standard TLS~1.3 already omits trusted roots (RFC~8446 \S4.4.2), the practical boundary separates single-tier endpoint-only from two-tier \texttt{leaf + ICA} chains that restore dual-direction Cat~3 stalls. Suppressing issuing ICAs~\cite{kampanakis_scas_ica} alongside roots is valid only when peers hold those anchors locally. Otherwise, because our stack assigns Master = TLS client and Outstation/RTU = TLS server (Fig.~\ref{fig:tls-mechanics}), \texttt{Srv ML-DSA-65 / Cli ECDSA} authenticates the RTU with \texttt{ML-DSA} while leaving the master on ECDSA (saving $-99.43$~ms on two-tier Cat~3, or zero stalls endpoint-only, yet leaving command identity reliant on ECDSA unless IEC~62351-5 HMACs are enforced). Our reversed test (\texttt{Srv ECDSA / Cli ML-DSA-65}) protects master command auth at a $+100$-ms Flight~3 stall; both are nonstandard transition architectures alongside unbenchmarked alternatives (RFC~7250 raw public keys, FN-DSA, KEMTLS~\cite{schwabe2020kemtls}, or PLANTS Merkle Tree Certificates~\cite{ietf_plants_mtc}).

Coalescing, PSK caveats, and reconnect storms: Linux \texttt{TCP\_CORK} clears marginal Cat~5 stalls at 1,448-B \gls{mss}, whose 252-B margin breaks at tunnel \gls{mss} $\le 1{,}400$~B, whereas single-tier Cat~3 clears \texttt{IW10} down to 1,200~B with zero Flight~2 segment headroom for extra extensions. Write coalescing via \texttt{TCP\_CORK} is therefore desirable on standard 1,448-B \gls{mss} Linux links when bulky \texttt{ML-DSA} flights sit just below a window ceiling and separate writes would stall. It should not be relied upon over smaller tunnel MTUs or sub-64~kbit/s links (where serialization dominates), and requires portable memory-BIO drains on non-Linux RTUs plus explicit uncorking before \texttt{STARTDT} telemetry. Whether PSK removes two-tier (\texttt{leaf + ICA}) stalls was not tested, its 6--8 segment \texttt{ClientHello} still stalls at \texttt{IW = 2/4}, and 20/20 reuse relies on expiry, rotation, revocation, and cold-restart policies. Even so, PSK resumption (\texttt{psk\_dhe\_ke}) is well suited to unstable links with frequent communication cuts and low-bandwidth feeders once an initial handshake completes because repeated reconnects reuse the cached ticket and avoid retransmitting \texttt{ML-DSA} certificate chains and signing CPU, while preserving fresh \texttt{ML-KEM} key exchange (provided disconnects are shorter than the ticket lifetime and cold starts still tolerate full auth). In a 100-RTU simultaneous reconnect storm over a 1~Mbit/s master uplink, 31--47~kB \texttt{ML-DSA} handshakes inject 3.1--4.7~MB ($>$25--38~s serialization plus verify CPU), motivating staggered backoff and PSK resumption.

Validity Threats: To define the scope and limits of our conclusions for field substations, we organize experimental constraints into three categories: testbed jitter and virtualization effects (internal validity), hardware and stack assumptions outside our tested Linux--OpenSSL setup (external validity), and how faithfully our metrics isolate protocol stalls from statistical noise (construct and statistical validity):
\begin{itemize}[leftmargin=*,nosep]
    \item Internal validity: WSL2 scheduling and 802.11 contention add tail variance (mitigated by shuffled blocks, offload disabling, and 0~ms jitter loss runs); bare-metal Linux reduces jitter while preserving exact RTT stall steps.
    \item External validity: Bounded by one Linux/OpenSSL stack (non-Linux masters, \texttt{wolfSSL}/\texttt{mbedTLS}, \texttt{strace} logs, portable memory-BIO \texttt{lwIP} flushing, \texttt{leaf + ICA}/\texttt{IW = 2/4} PSK, reconnect storms, periodic re-keying, 536-B MSS RTUs, CRL/OCSP or 62351-8 OID bloat, L2 TT6 re-keying, and CIP-015 TAPs remain untested), Python~3.13 RAM overhead, 2\% loss only, and $N=3$ / $N=6$ narrowband checks.
    \item Construct \& statistical validity: \texttt{Setup} vs.\ \texttt{To-STARTDT} exposes Flight~3 stalls without conflating post-\texttt{STARTDT} \texttt{t1}; 2\% loss includes SYN/RTO + TLS recovery. Tight 1--2~ms IQRs and 3.96\% SYN-loss \texttt{p95} cliffs are controlled via \texttt{p90}/\texttt{p98}, Holm tests, and bootstrap CIs (zero-straddling CIs imply no detected shift at $\sim\pm 30$-ms minimum detectable effect, not TOST equivalence; raw arrays require \texttt{-{}-save-raw-trials}).
\end{itemize}

Utility deployment roadmap: Pending interoperability, downgraded protection (hybrid groups await IEC~62351-3 codification), and revocation tests, our findings support three-phased actions:
\begin{enumerate}[label=\arabic*),leftmargin=*,nosep]
    \item Near term ($\ge 1$~Mbit/s links): Enable \texttt{SecP256r1MLKEM768} or \texttt{X25519MLKEM768} with ECDSA immediately for HNDL defense while checking OT deep-packet-inspection firewalls against larger \texttt{ClientHello}s (interim bridge under NIST~IR~8547~\cite{nist_ir_8547}, deprecating classical public keys after 2030 and disallowing after 2035).
    \item Post-quantum authentication migration: For single-tier hierarchies, pair \texttt{ML-DSA-44/65} with local anchors, Linux \texttt{TCP\_CORK} (or portable memory-BIO \texttt{lwIP} drains), and policy-governed \texttt{psk\_dhe\_ke} resumption on ARM gateways. For two-tier Cat~3 (\texttt{leaf + ICA}), deploy \texttt{ML-DSA-44} (\texttt{c12\_ica}), symmetric \texttt{IW25} (Table~\ref{tab:mitigation-comparison}), or accept $+200$~ms.
    \item Legacy narrowband feeders ($\le 19.2$~kbit/s): Retain hybrid KEM or cached resumption until feeder bandwidth is upgraded.
\end{enumerate}

\begin{table*}[t]
\centering
\caption{Comparison of Transport, Protocol, and PKI Mitigation Strategies for Post-Quantum IEC~62351-3 Telecontrol\label{tab:mitigation-comparison}}
\setlength{\tabcolsep}{1.8pt}
\renewcommand{\arraystretch}{1.02}
\fontsize{6.1}{7.0}\selectfont
\begin{tabular*}{\textwidth}{@{\extracolsep\fill}p{0.17\textwidth}>{\raggedright\arraybackslash}p{0.27\textwidth}>{\raggedright\arraybackslash}p{0.17\textwidth}>{\raggedright\arraybackslash}p{0.34\textwidth}@{}}
\toprule
Mitigation Strategy & Measured Effect (This Testbed) & Evaluated Scope & Deployment Prerequisites \& Trade-Offs \\
\midrule
Root / ICA omission & Eliminates dual stalls at Cat~3 ($-200$~ms, 100~ms WAN) & Single-tier vs.\ two-tier PKI & Valid only when matching root/ICA anchor is pre-installed on verifying peer \\
\texttt{TCP\_CORK} coalescing & Compacts \texttt{l5\_noroot} to 10~segs ($-198$~ms @1448~B / $-89.8$~ms ctrl RPi) & Linux socket (1,200--1,448\,B) & Linux/OpenSSL specific; 252-B headroom breaks at $\le 1{,}400$-B tunnel MSS \\
Mixed \texttt{Srv-PQC/Cli-ECDSA} & Drops Fl.\,3 stall ($-99.4$\,ms \texttt{l3\_ica}) while shifting post-quantum risk to master ECDSA & Asymmetric mTLS ablations & Authenticates RTU (server) w/ \texttt{ML-DSA} but leaves master (client) on ECDSA; reverses command risk w/o 62351-5 HMAC \\
TLS~1.3 PSK (\texttt{psk\_dhe\_ke}) & Skips repeated \texttt{ML-DSA} auth; keeps fresh KEM (302--303.3~ms) & Single-tier reconnects & Requires bounded ticket lifetime, key rotation, restart fallback, revocation sync \\
Symmetric \texttt{IW25} & Eliminates all full-chain stalls up to Cat~5 (305.4~ms) & Linux route configuration & Proposed tuning requires coordinated master + outstation kernel configuration \\
Hybrid KEM + ECDSA & Zero unconstrained stalls; $+19$~ms @1M, $+37\%$ @64k & Broadband--narrowband & Immediate HNDL protection while PKI/middleware adapt for \texttt{ML-DSA} \\
\bottomrule
\end{tabular*}
\end{table*}

\section{Conclusions}\label{sec:conclusion}
Migrating IEC~60870-5-104 to post-quantum TLS~1.3 is constrained less by cryptographic compute speed than by PKI chain depth, TCP congestion-window limits, and narrowband link serialization:
\begin{enumerate}[label=\arabic*),leftmargin=*,nosep]
    \item Deploy hybrid key exchange now (RQ1): Pairing ECDSA certificates with hybrid \texttt{ML-KEM} eliminates HNDL exposure with zero extra WAN stalls on $\ge 1$~Mbit/s links and no practical 2\% packet-loss penalty, leaving serialization overhead minor until narrowband rates ($+36.7\%$ at 64~kbit/s).
    \item Keep Category~3 PKI single-tier (RQ2): Sending only endpoint (\texttt{no\_root}) certificates keeps mutual \texttt{ML-DSA-65} within \texttt{IW10} down to 1,200-B tunnel \gls{mss}, whereas two-tier \texttt{leaf + ICA} chains re-introduce $+200$-ms bilateral stalls unless utilities adopt \texttt{ML-DSA-44}, symmetric \texttt{IW25}, or one-sided ECDSA clients.
    \item Coalesce Linux writes, use PSK on churn-prone links, and match hardware to link speed (RQ3):  Linux \texttt{TCP\_CORK} packs uncoalesced Cat~5 flights within \texttt{IW10} at 1,448-B \gls{mss} (only when tunnel \gls{mss} stays above 1,400~B), while PSK skips repeated \texttt{ML-DSA} certificates on single-tier reconnects under strict ticket policies, making it particularly effective on low-bandwidth feeders or unstable links with frequent dropouts. Raspberry Pi~3~A+ hardware executes Cat~5 handshakes in 18.6--22.6~ms, whereas sub-64~kbit/s feeders become serialization-bound (6.1~s at 64~kbit/s; 19.51~s at 19.2~kbit/s).
    \item Update IEC~62351 promptly: Standardizing NIST PQC suites inside IEC~62351 (aligned with NIST~IR~8547~\cite{nist_ir_8547} US federal policy and EU roadmaps~\cite{eu_nis_pqc_roadmap_2025}) lets utilities fielding 15--25~year substations today deploy quantum-resistant equipment once rather than retrofitting again.
\end{enumerate}


\section*{Data Availability and AI Usage}
Source code (\texttt{\_tls\_o35}), build/PKI scripts, harnesses (\texttt{-{}-save-raw-trials}), Lua dissectors, \texttt{.pcap} traces, and analysis scripts accompany this submission on the journal portal, with public DOI archival upon acceptance.

Gemini 4 Hydrogen (Gemini Hydrogen) was used as an assistive tool for coding, testing support, and manuscript review; all technical claims, experimental results, and final text were verified by the authors.

\bibliographystyle{IEEEtran}
\bibliography{references}

\end{document}

%% file: acronyms.tex
\newacronym{iec}{IEC}{International Electrotechnical Commission}
\newacronym{dnp}{DNP}{Distributed Network Protocol}
\newacronym{tcpip}{TCP/IP}{Transmission Control Protocol / Internet Protocol}
\newacronym{ot}{OT}{Operational Technology}
\newacronym{tls}{TLS}{Transport Layer Security}
\newacronym{mtls}{mTLS}{Mutual Transport Layer Security}
\newacronym{pqc}{PQC}{Post-Quantum Cryptography}
\newacronym{kem}{KEM}{Key Encapsulation Mechanism}
\newacronym{pki}{PKI}{Public Key Infrastructure}
\newacronym{ca}{CA}{Certificate Authority}
\newacronym{rtu}{RTU}{Remote Terminal Unit}
\newacronym{ied}{IED}{Intelligent Electronic Device}
\newacronym{scada}{SCADA}{Supervisory Control and Data Acquisition}
\newacronym{mtu}{MTU}{Maximum Transmission Unit}
\newacronym{mss}{MSS}{Maximum Segment Size}
\newacronym{wan}{WAN}{Wide Area Network}
\newacronym{lan}{LAN}{Local Area Network}
\newacronym{rtt}{RTT}{Round-Trip Time}
\newacronym{aead}{AEAD}{Authenticated Encryption with Associated Data}
\newacronym{apdu}{APDU}{Application Protocol Data Unit}
\newacronym{asdu}{ASDU}{Application Service Data Unit}
\newacronym{nist}{NIST}{National Institute of Standards and Technology}

%% file: references.bib
@article{gunduz2020cyber,
  title={Cyber-security on smart grid: Threats and potential solutions},
  author={Gunduz, Muhammed Zekeriya and Das, Resul},
  journal={Computer Networks},
  volume={169},
  pages={107094},
  year={2020},
  publisher={Elsevier},
  doi={10.1016/j.comnet.2019.107094}
}

@techreport{cherepanov2017win32,
  title={{Win32/Industroyer}: A new threat for industrial control systems},
  author={Cherepanov, Anton},
  institution={ESET},
  type={White Paper},
  year={2017},
  month=jun,
  url={https://www.welivesecurity.com/wp-content/uploads/2017/06/Win32_Industroyer.pdf}
}

@techreport{nist_fips_203,
  author={{National Institute of Standards and Technology}},
  title={Module-Lattice-Based Key-Encapsulation Mechanism Standard},
  institution={U.S. Department of Commerce},
  type={Federal Information Processing Standards Publication (FIPS)},
  number={NIST FIPS 203},
  year={2024},
  month=aug,
  doi={10.6028/NIST.FIPS.203},
  url={https://doi.org/10.6028/NIST.FIPS.203}
}

@techreport{nist_fips_204,
  author={{National Institute of Standards and Technology}},
  title={Module-Lattice-Based Digital Signature Standard},
  institution={U.S. Department of Commerce},
  type={Federal Information Processing Standards Publication (FIPS)},
  number={NIST FIPS 204},
  year={2024},
  month=aug,
  doi={10.6028/NIST.FIPS.204},
  url={https://doi.org/10.6028/NIST.FIPS.204}
}

@techreport{nist_fips_205,
  author={{National Institute of Standards and Technology}},
  title={Stateless Hash-Based Digital Signature Standard},
  institution={U.S. Department of Commerce},
  type={Federal Information Processing Standards Publication (FIPS)},
  number={NIST FIPS 205},
  year={2024},
  month=aug,
  doi={10.6028/NIST.FIPS.205},
  url={https://doi.org/10.6028/NIST.FIPS.205}
}

@techreport{nist_ir_8547,
  author={Moody, Dustin and Perlner, Ray and Regenscheid, Andrew and Robinson, Angela and Cooper, David},
  title={Transition to Post-Quantum Cryptography Standards},
  institution={National Institute of Standards and Technology},
  type={NIST Internal Report (IR)},
  number={NIST IR 8547 (Final)},
  year={2026},
  month=oct,
  note={Published 27 October 2026 following Nov. 2024 Initial Public Draft},
  doi={10.6028/NIST.IR.8547},
  url={https://csrc.nist.gov/pubs/ir/8547/final}
}

@techreport{eu_nis_pqc_roadmap_2025,
  author={{NIS Cooperation Group}},
  title={A Coordinated Implementation Roadmap for the Transition to Post-Quantum Cryptography},
  institution={European Commission / NIS Cooperation Group},
  type={Coordinated Roadmap},
  year={2025},
  month=jun,
  url={https://digital-strategy.ec.europa.eu/en/library/coordinated-implementation-roadmap-transition-post-quantum-cryptography}
}

@techreport{iec62351_3_2023,
  author={{International Electrotechnical Commission}},
  title={{IEC 62351-3:2023}: Power systems management and associated information exchange --- Data and communications security --- Part 3: Communication network and system security --- Profiles including {TCP/IP}},
  institution={IEC},
  type={International Standard, Edition 2.0},
  year={2023},
  month=jun
}

@misc{eu_pqc_roadmap_2024,
  author={{European Commission}},
  title={Commission Recommendation ({EU}) 2024/1101 of 11 April 2024 on a Coordinated Implementation Roadmap for the transition to Post-Quantum Cryptography},
  howpublished={Official Journal of the European Union, L 2024/1101 (C(2024) 2258)},
  year={2024},
  month=apr
}

@techreport{eset_industroyer2_2022,
  author={{ESET Research}},
  title={Industroyer2: Industroyer reloaded},
  institution={ESET WeLiveSecurity},
  year={2022},
  month=apr,
  url={https://www.welivesecurity.com/2022/04/12/industroyer2-industroyer-reloaded/}
}

@inproceedings{sikeridis2020pq,
  author={Sikeridis, Dimitrios and Kampanakis, Panos and Devetsikiotis, Michael},
  title={Post-Quantum Authentication in {TLS 1.3}: A Performance Study},
  booktitle={Proceedings of the Network and Distributed System Security Symposium (NDSS)},
  year={2020},
  doi={10.14722/ndss.2020.24203}
}

@inproceedings{paquin2020pq,
  author={Paquin, Christian and Stebila, Douglas and Tamvada, Goutam},
  title={Benchmarking Post-Quantum Cryptography in {TLS}},
  booktitle={Post-Quantum Cryptography (PQCrypto 2020)},
  series={Lecture Notes in Computer Science},
  volume={12100},
  pages={72--91},
  publisher={Springer},
  year={2020},
  doi={10.1007/978-3-030-44223-1_5}
}

@misc{rfc8446,
  author={Rescorla, Eric},
  title={The Transport Layer Security ({TLS}) Protocol Version 1.3},
  howpublished={IETF RFC 8446},
  year={2018},
  month=aug,
  url={https://www.rfc-editor.org/rfc/rfc8446}
}

@inproceedings{wright2016limitations,
  author={Wright, James and Wolthusen, Stephen D.},
  title={Limitations of {IEC 62351-3}'s Public Key Management},
  booktitle={2016 IEEE 24th International Conference on Network Protocols (ICNP)},
  year={2016},
  doi={10.1109/ICNP.2016.7785322}
}

@article{hussain2020review,
  author={Hussain, S. M. Suhail and Ustun, Taha Selim and Kalam, Akhtar},
  title={A Review of {IEC 62351} Security Mechanisms for {IEC 61850} Message Exchanges},
  journal={{IEEE} Transactions on Industrial Informatics},
  volume={16},
  number={9},
  pages={5643--5654},
  year={2020},
  doi={10.1109/TII.2019.2956734}
}

@article{adhikari2017wams,
  author={Adhikari, Uttam and Morris, Thomas and Pan, Shengyi},
  title={{WAMS} Cyber-Physical Test Bed for Power System, Cybersecurity Study, and Data Mining},
  journal={{IEEE} Transactions on Smart Grid},
  volume={8},
  number={6},
  pages={2744--2753},
  year={2017},
  doi={10.1109/TSG.2016.2537210}
}

@misc{goncalves2025quantum,
  author={Goncalves, Brian and Mahari, Arash and Mashatan, Atefeh and Arani, Mohammadreza F. M. and Kassouf, Marthe},
  title={Quantum Computing Threats to {IEC 62351} Cryptographic Algorithms: An In-Depth Analysis},
  howpublished={TechRxiv preprint (non-peer-reviewed)},
  year={2025},
  doi={10.36227/techrxiv.175355354.46198716/v1}
}

@article{castillo2026routable,
  author={Castillo, Tom\'as and Ch\'avez, H\'ector and Valencia, Claudio and Soto, Ismael and Kaschel, H\'ector},
  title={Cryptographic Overhead and Protection Performance in Routable {87L} Communications: A Real-Time Simulation Study},
  journal={Electricity},
  volume={7},
  number={4},
  pages={149},
  year={2026},
  doi={10.3390/electricity7040149}
}

@article{lan2026hybrid,
  author={Lan, Jinghong and Chen, Cen and Lv, Zhuo and Zou, Qi and Li, Nuannuan and Peng, Cong},
  title={Hybrid Authentication with Post-Quantum Certificates for Distributed Communication Systems},
  journal={Information},
  volume={17},
  number={12},
  pages={1221},
  year={2026},
  doi={10.3390/info17121221}
}

@misc{tinyrtu_repo,
  author={Bohigas-Daranas, Ferran},
  title={{tinyRTU}: Modular Multi-Protocol Substation Gateway and Telecontrol Testbed},
  howpublished={GitHub repository},
  year={2026},
  url={https://github.com/ferranbd/tinyRTU},
  note={Private during manuscript preparation; planned public release upon publication}
}

@inproceedings{schwabe2020kemtls,
  author={Schwabe, Peter and Stebila, Douglas and Wiggers, Thom},
  title={Post-Quantum {TLS} Without Handshake Signatures},
  booktitle={Proceedings of the 2020 ACM SIGSAC Conference on Computer and Communications Security (CCS '20)},
  pages={1461--1480},
  year={2020},
  publisher={ACM},
  doi={10.1145/3372297.3423350}
}

@techreport{ietf_plants_mtc,
  author={Benjamin, David and O'Brien, Devon and Westerbaan, Bas and Valenta, Luke and Valsorda, Filippo},
  title={Merkle Tree Certificates},
  institution={Internet Engineering Task Force (IETF) PLANTS Working Group},
  type={Internet-Draft},
  number={draft-ietf-plants-merkle-tree-certs},
  year={2026},
  url={https://datatracker.ietf.org/doc/draft-ietf-plants-merkle-tree-certs/}
}

@techreport{kampanakis_scas_ica,
  author={Kampanakis, Panos and Sikeridis, Dimitrios},
  title={Suppressing Intermediate {CA} Certificates in {TLS 1.3}},
  institution={Internet Engineering Task Force (IETF)},
  type={Internet-Draft},
  number={draft-kampanakis-tls-scas},
  year={2021},
  url={https://datatracker.ietf.org/doc/draft-kampanakis-tls-scas/}
}

@inproceedings{kampanakis2024ttlb,
  author={Kampanakis, Panos and Childs-Klein, Will},
  title={The Impact of Data-Heavy, Post-Quantum {TLS 1.3} on the Time-To-Last-Byte of Real-World Connections},
  booktitle={Proceedings of the Workshop on Measurements, Attacks, and Defenses for the Web (MADweb '24)},
  year={2024},
  doi={10.14722/madweb.2024.23010}
}

@inproceedings{paul2022mixed,
  author={Paul, Sebastian and Kuzovkova, Yulia and Lahr, Norman and Niederhagen, Ruben},
  title={Mixed Certificate Chains for the Transition to Post-Quantum Authentication in {TLS 1.3}},
  booktitle={Proceedings of the 2022 ACM SIGSAC Conference on Computer and Communications Security (ASIA CCS '22)},
  year={2022},
  publisher={ACM},
  doi={10.1145/3488932.3497755}
}

@inproceedings{sosnowski2023pqtls,
  author={Sosnowski, Markus and Wiedner, Florian and Hauser, Eric and Steger, Lion and Schoinianakis, Dimitrios and Gallenm{\"u}ller, Sebastian and Carle, Georg},
  title={The Performance of Post-Quantum {TLS 1.3}},
  booktitle={Companion of the 19th International Conference on Emerging Networking EXperiments and Technologies (CoNEXT Companion '23)},
  year={2023},
  publisher={ACM},
  doi={10.1145/3624354.3630585}
}

@misc{rahul2026mtls,
  author={{Rahul} and Hanawal, Manjesh K. and Kulkarni, Sameer G. and V, Saravanan and Reddy, K. Tirumaleswar},
  title={{PQC Migration}: End-to-End Performance Profiling of Post-Quantum Cryptographic Algorithms in {mTLS}},
  howpublished={arXiv preprint arXiv:2611.21206},
  year={2026},
  url={https://arxiv.org/abs/2611.21206}
}
